\documentclass[aps,prd,singlecolumn,superscriptaddress,longbibliography,nofootinbib]{revtex4-2}

\usepackage[utf8]{inputenc}
\usepackage[T1]{fontenc}
\usepackage{amsmath,amssymb,bm}
\usepackage{graphicx}
\usepackage[dvipsnames]{xcolor}
\usepackage{xr-hyper}
\usepackage{hyperref}

\definecolor{citecol}{RGB}{0,128,64}
\definecolor{figcol}{RGB}{190,20,50}
\definecolor{tabcol}{RGB}{214,110,0}
\definecolor{linkcol}{RGB}{0,70,180}
\definecolor{urlcol}{RGB}{120,40,160}
\hypersetup{colorlinks=true,linkcolor=linkcol,citecolor=citecol,urlcolor=urlcol,
  pdftitle={Comb-referenced co-resonant ring-cavity polarimetry with squeezed-light readout for ultralight axion dark matter},
  pdfauthor={Tai Hyun Yoon}}
\newcommand{\figref}[1]{\hyperref[#1]{\textcolor{figcol}{Fig.~\ref*{#1}}}}
\newcommand{\Figref}[1]{\hyperref[#1]{\textcolor{figcol}{Figure~\ref*{#1}}}}% sentence-initial
\newcommand{\tabref}[1]{\hyperref[#1]{\textcolor{tabcol}{Table~\ref*{#1}}}}
\newcommand{\eqnref}[1]{\hyperref[#1]{\textcolor{linkcol}{Eq.~(\ref*{#1})}}}
\newcommand{\secref}[1]{\hyperref[#1]{\textcolor{linkcol}{Sec.~\ref*{#1}}}}
\makeatletter
\newcommand*{\addFileDependency}[1]{\typeout{(#1)}\@addtofilelist{#1}\IfFileExists{#1}{}{\typeout{No file #1.}}}
\makeatother

\newcommand{\gag}{g_{a\gamma\gamma}}
\newcommand{\rhoDM}{\rho_{\mathrm{DM}}}
\newcommand{\Fin}{\mathcal{F}}
\newcommand{\dnu}{\delta\nu_{sp}}

\begin{document}

\title{Comb-referenced co-resonant ring-cavity polarimetry with squeezed-light readout\\ for ultralight axion dark matter}

\author{Tai Hyun Yoon}
\email{thyoon@korea.ac.kr}
\affiliation{Department of Physics and School of Quantum, Korea University, Seoul 02841, Republic of Korea}
\affiliation{Center for Molecular Spectroscopy and Dynamics, Institute for Basic Science (IBS), Seoul 02841, Republic of Korea}

\author{Eunil Won}
\email{eunilwon@korea.ac.kr}
\affiliation{Department of Physics, Korea University, Seoul 02841, Republic of Korea}

\date{\today}

\begin{abstract}
A coherently oscillating axion-like dark-matter field induces circular birefringence in the propagation of light through the axion--photon coupling, which allows a field-free optical search for ultralight axions. Ring cavities can coherently enhance the resulting polarization rotation, but the first such search, DANCE Act-1, was limited by a large resonance mismatch between the carrier and signal polarizations and by technical noise. We propose a 1542\,nm co-resonant ring-cavity polarimeter that addresses these limitations. An optical frequency comb continuously measures the s--p resonance splitting and provides an absolute reference for tuning the two polarization modes into co-resonance. Axion-induced p-polarized sidebands are detected by homodyne readout, with squeezed vacuum available for quantum-noise reduction. We derive the axion response of the ring cavity, including its geometric factor and polarization-mode detuning, and quantify the effects of intrinsic optical loss and technical polarization noise. For a 1\,m-scale cavity, the proposed scheme probes ultralight axion-like dark matter in the mass range $10^{-17}\lesssim m_a\lesssim10^{-10}$\,eV, with projected sensitivity extending beyond existing laboratory constraints on the axion--photon coupling. We find that achieving this reach depends primarily on suppressing classical polarization noise and maintaining s--p co-resonance, establishing these as the central experimental requirements.
\end{abstract}

\maketitle

%=====================================================================
\section{Introduction}
\label{sec:intro}
%=====================================================================

The nature of dark matter (DM) remains one of the central open questions in particle physics and cosmology. The quantum chromodynamics (QCD) axion~\cite{Peccei1977,Weinberg1978,Wilczek1978}, originally motivated by the strong-CP problem (the absence of observed charge-conjugation--parity violation in QCD), and more general axion-like particles (ALPs) arising in extensions of the Standard Model are well-motivated DM candidates~\cite{Preskill1983,Abbott1983,Dine1983}. Cavity haloscopes~\cite{Sikivie1983} now operate at or beyond the standard quantum limit in the $\mu$eV mass range. HAYSTAC, for example, has demonstrated a squeezed-state receiver in an axion search~\cite{Backes2021}. At much lower masses, $m_a\lesssim10^{-10}$\,eV, the axion field oscillates at sub-MHz frequencies with a coherence time $\tau_c\simeq2\pi/(m_av^2)$, where $v\sim10^{-3}$ is the virial velocity. There, microwave cavity haloscopes become impractical, because a resonator matched to the axion Compton frequency would be prohibitively large. Lumped-element LC circuits~\cite{Ouellet2019,Salemi2021,Brouwer2022} and optical polarimetry cover lower masses; \figref{fig:fig4} (\secref{sec:sensitivity}) places the existing searches and this proposal on the axion mass axis.

Even in the absence of an external magnetic field, a coherently oscillating axion background makes the propagation of light circularly birefringent~\cite{Carroll1990}.
Optical cavities can accumulate the resulting polarization rotation. Several geometries have been proposed: a double-pass bow-tie ring cavity~\cite{Obata2018}, birefringent cavities~\cite{Liu2019}, Michelson or Mach--Zehnder configurations~\cite{DeRocco2018}, and gravitational-wave detectors, both ground-based~\cite{Nagano2019} and space-based with a polarization-sensitive optical bench~\cite{Gue2025,Yao2025}. A recent comparative analysis of these interferometric configurations~\cite{Krauss2026} shows that linear Fabry--P\'erot arms lose the signal through helicity reversal at normal incidence, except near their free spectral range. Ring and bow-tie cavities avoid this over a broad band and are already operating, at the price of oblique-incidence phase shifts that must be compensated. That compensation is the subject of \secref{sec:coresonance}. Birefringent linear cavities~\cite{Liu2019,Pandey2024} also avoid the cancellation, but only within a narrow, tunable band where the splitting of their polarization modes matches the axion frequency. Three first searches have reported null results: DANCE Act-1 with a bow-tie cavity~\cite{Oshima2023}, ADBC with a tunable birefringent cavity~\cite{Pandey2024}, and LIDA with a high-power linear-polarization cavity~\cite{Heinze2024}. They cover narrow mass windows between $10^{-14}$ and $6\times10^{-8}$\,eV (\figref{fig:fig4}). Squeezed light was proposed early for such cavities~\cite{Martynov2020}, but it has not yet been used in an optical axion search. A field-free microwave counterpart uses twisted cavity resonators whose bulk modes carry near-unity electromagnetic helicity, so that the axion modulates the frequency, and hence the phase, of a single pumped mode; it targets $10^{-22}$--$10^{-14}$\,eV, below and overlapping the range considered here (\figref{fig:fig4})~\cite{Bourhill2023}.

The first bow-tie search, DANCE Act-1, set a 24\,h limit $\gag\lesssim8\times10^{-4}$\,GeV$^{-1}$, five orders of magnitude above its own shot-noise limit~\cite{Oshima2023}. Two causes were identified. The first was the difference between the s- and p-polarized reflection phases of the oblique mirrors. The resulting s--p resonance splitting changed from 2.52(2)\,MHz to 0.50(2)\,MHz during the two-week observation, and the p finesse was 195 compared with 2850 for s~\cite{Oshima2023}. The second was classical noise: laser intensity noise, frequency-noise coupling and mechanical resonances~\cite{Oshima2023}. Co-resonance has been pursued with an auxiliary cavity~\cite{Fujimoto2021}. It has also been demonstrated with zero-phase-shift mirrors and a wavelength-tunable laser, using an offline calibration of the s--p phase difference and a 24\,h stability record~\cite{Kume2025}.

This paper makes four contributions, all realized in the single apparatus of \figref{fig:fig1}. Derivations and design details are given in the Supplementary Material (SM).
\begin{enumerate}
\item[(i)] An extension of wavelength-tuned co-resonance~\cite{Kume2025} to an absolute, frequency-comb-referenced, continuously servoed protocol. It measures $\dnu$ in real time during science data and corrects coating-phase drifts (\secref{sec:coresonance}).
\item[(ii)] A linear homodyne readout of the p-polarized signal with squeezed-vacuum injection and pre-detection phase-sensitive amplification. We explain why a photon-counting readout is unsuitable here (\secref{sec:readout}).
\item[(iii)] A quantum-noise analysis that includes intrinsic mirror loss. It shows when squeezing helps and which readout port is optimal (\secref{sec:readout} and \textcolor{linkcol}{Sec.~S-B}).
\item[(iv)] A staged sensitivity projection with explicit technical-noise requirements (\hyperref[sec:sensitivity]{\textcolor{linkcol}{Secs.~\ref*{sec:sensitivity}}} and \hyperref[sec:technical]{\textcolor{linkcol}{\ref*{sec:technical}}}). It culminates in a third stage built on a cryogenic monolithic silicon ring with crystalline mirrors (\secref{sec:stage3}).
\end{enumerate}
\begin{figure*}[t]
\includegraphics[width=\textwidth]{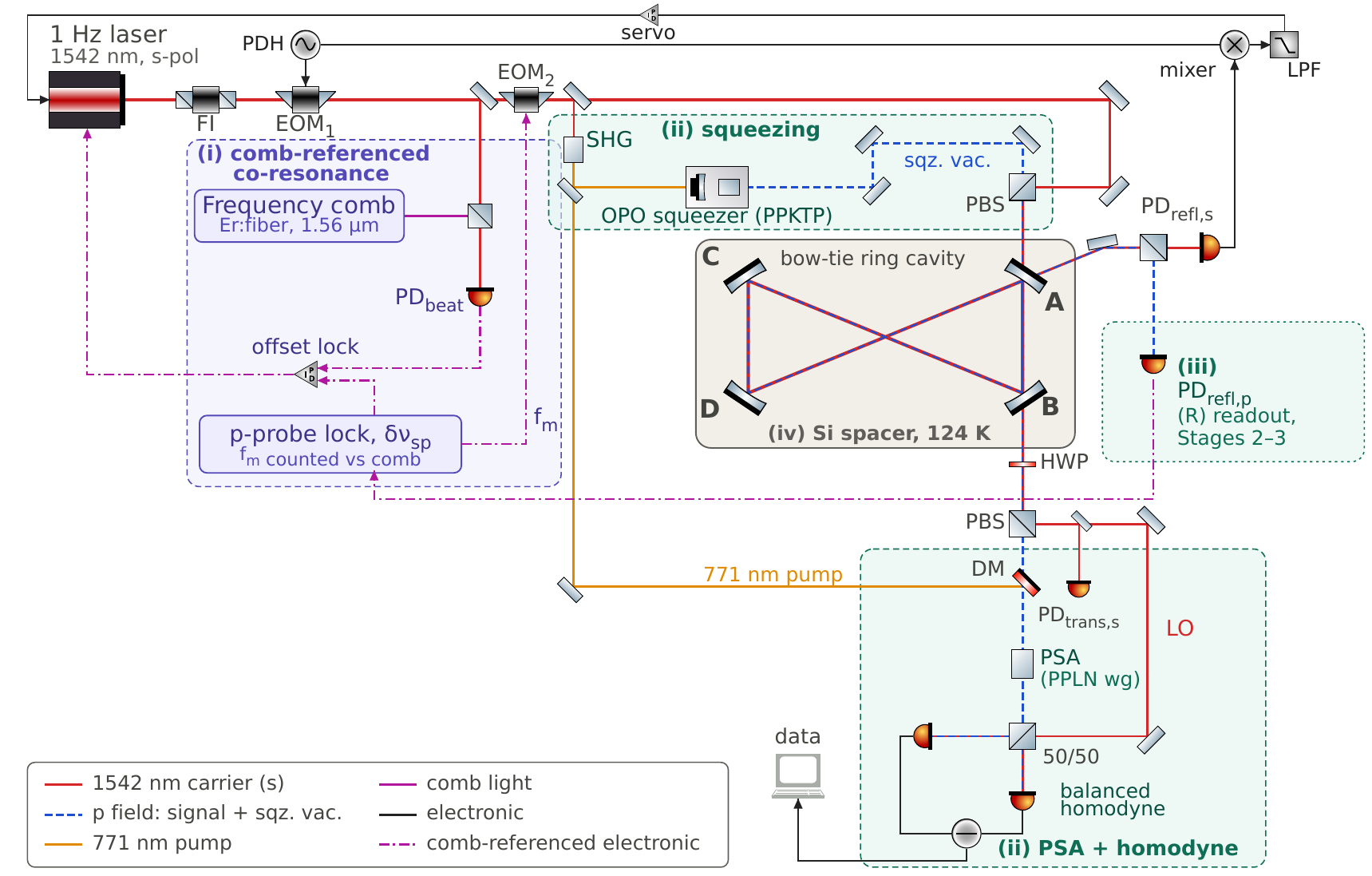}
\caption{\label{fig:fig1}Experimental setup (not to scale); line styles are given in the inset legend. A 1\,Hz-linewidth laser passes a Faraday isolator (FI) and electro-optic modulators EOM$_1$ (Pound--Drever--Hall, PDH, lock) and EOM$_2$ (p-polarized probe sideband at $f_m$), and is reflected by a polarizing beam splitter (PBS) into the input coupler A of the bow-tie ring cavity (mirrors A--D; $l_1=45.5$\,cm, $l_2=4.5$\,cm, $\xi\simeq0.82$; \secref{sec:theory}). The reflected field leaves A along the D--A leg; its s part on $\mathrm{PD}_{\rm refl,s}$ gives the PDH error signal (mixer, low-pass filter LPF, servo). Tags (i)--(iv) follow the contributions of \secref{sec:intro}. (i)~The laser--comb beat note on $\mathrm{PD}_{\rm beat}$ is held fixed by a slow offset lock acting on the cavity, which the PDH-locked laser follows; the probe sideband is locked to the p resonance with $\mathrm{PD}_{\rm refl,p}$, and $f_m$ counted against the comb gives the s--p splitting $\dnu$, which sets the offset-lock point (\secref{sec:coresonance}). (ii)~Second-harmonic generation (SHG) pumps the optical parametric oscillator (OPO); its squeezed vacuum enters the p port through the input PBS. In transmission, a half-wave plate (HWP) and PBS separate the s carrier, used as local oscillator (LO; power monitored on $\mathrm{PD}_{\rm trans,s}$), from the p field, which is amplified in the phase-sensitive amplifier (PSA; pump coupled by the dichroic mirror DM) and measured by balanced homodyne detection (Stage~1; \secref{sec:readout}). (iii)~Reflection readout of the p field at $\mathrm{PD}_{\rm refl,p}$, used in Stages~2 and 3 (\textcolor{linkcol}{Sec.~S-B}). (iv)~Monolithic spacer, Si at 124\,K in Stage~3 (\secref{sec:stage3}).}
\end{figure*}

Throughout this work, we treat the virialized axion field as a classical Gaussian random field. Quantum-mechanical treatments of continuous axion measurement support this~\cite{Bao2026}. All quantum resources therefore reside on the detector side.

%=====================================================================
\section{Axion-induced rotation in a co-resonant ring cavity}
\label{sec:theory}
\begin{figure*}[t]
\includegraphics[width=0.9\textwidth]{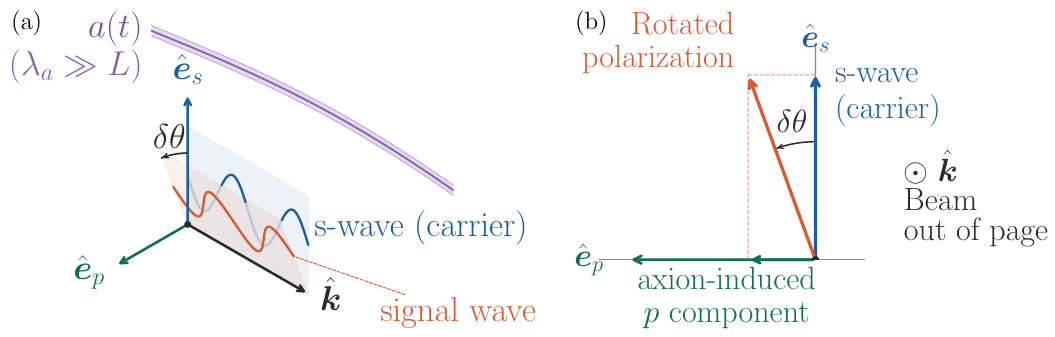}
\caption{\label{fig:fig2}Axion-induced rotation of the polarization plane. (a)~Three-dimensional view of the s-polarized carrier (blue) and of the rotated field (orange), both propagating along $\hat{\bm k}$. The polarization plane is rotated by $\delta\theta$, exaggerated here for illustration. Within one coherence time the axion field $a(t)$ (purple) is a sinusoid with constant amplitude and phase [\eqnref{eq:axionfield}]. The scale of its spatial variation, the de Broglie wavelength $\lambda_a=2\pi/(m_av)$, far exceeds the cavity size, $\lambda_a\gg L$, so the field is uniform over the light path. (b)~Projection onto the $(\hat{\bm e}_s,\hat{\bm e}_p)$ plane, with the beam pointing out of the page. The p component of the rotated field, $\sin\delta\theta\simeq\delta\theta$ times the carrier amplitude, is the axion signal [\eqnref{eq:coupledmode}]. The basis $(\hat{\bm e}_s,\hat{\bm e}_p,\hat{\bm k})$ is right-handed [\eqnref{eq:thetadef}].}
\end{figure*}

%=====================================================================
We use natural units, $\hbar=c=1$, and restore SI units in numerical estimates. The axion--photon interaction Lagrangian contains $\mathcal{L}\supset-\tfrac14\gag\,aF_{\mu\nu}\tilde F^{\mu\nu}$. Within one coherence interval, the local axion field may be written as
\begin{equation}
a(t)=A_\tau\cos\left(m_at+\delta_\tau\right),
\label{eq:axionfield}
\end{equation}
where $m_a$ is the unknown axion mass, $A_\tau$ is a Rayleigh-distributed amplitude, and $\delta_\tau$ is a random phase. Assuming that axions constitute the local Galactic DM with energy density $\rhoDM\simeq0.3$\,GeV\,cm$^{-3}$, the amplitude is normalized by $\langle A_\tau^2\rangle=2\rhoDM/m_a^2$. The local axion field is a superposition of many plane waves with random phases and a virial velocity dispersion $v\sim10^{-3}$. Consequently, $A_\tau$ and $\delta_\tau$ remain approximately constant only over the coherence time
\begin{equation}
\tau_c\simeq\frac{2\pi}{m_av^2}\approx1.3\,\mathrm{yr}\left(\frac{10^{-16}\,\mathrm{eV}}{m_a}\right),
\label{eq:tauc}
\end{equation}
and vary stochastically on longer time scales~\cite{Obata2018,Nakatsuka2022,Bao2026}.
This field
splits the dispersion of the two circular-polarization (helicity) modes $\pm$ of a plane wave with wave number $k=|\bm{k}|=2\pi/\lambda$:
\begin{equation}
\omega_\pm^2=k^2\Bigl(1\pm\frac{\gag\dot a}{k}\Bigr),\qquad
v_{{\rm ph},\pm}\equiv\frac{\omega_\pm}{k}\simeq1\pm\frac{\gag\dot a}{2k},
\label{eq:dispersion}
\end{equation}
where $v_{{\rm ph},\pm}$ are the phase velocities~\cite{Carroll1990,Obata2018}. For $\lambda=1542$\,nm, $k\simeq4.1\times10^{6}$\,m$^{-1}$. Taking for $\dot a$ its rms amplitude, $m_a\langle A_\tau^2\rangle^{1/2}=\sqrt{2\rhoDM}$ [\eqnref{eq:axionfield}], gives $\gag\sqrt{2\rhoDM}/k\simeq3\times10^{-22}$ for $\gag=10^{-10}$\,GeV$^{-1}$, independent of $m_a$, so the expansion is extremely accurate. To define the polarization angle we use, on every leg, the transverse basis $(\hat{\bm e}_s,\hat{\bm e}_p)$ of the cavity. Here $\hat{\bm e}_s$ is normal to the (planar) cavity plane, $\hat{\bm e}_p$ lies in that plane, and $(\hat{\bm e}_s,\hat{\bm e}_p,\hat{\bm k})$ is right-handed. A linearly polarized wave is written as
\begin{equation}
\begin{aligned}
\bm E(\bm r,t)&=E_0\bigl(\cos\theta\,\hat{\bm e}_s+\sin\theta\,\hat{\bm e}_p\bigr)\cos(\bm k\cdot\bm r-\omega_0t)\\
&=E_0\,\mathrm{Re}\Bigl[\tfrac{1}{\sqrt2}\bigl(e^{-i\theta}\hat{\bm e}_++e^{+i\theta}\hat{\bm e}_-\bigr)e^{i(\bm k\cdot\bm r-\omega_0t)}\Bigr],
\end{aligned}
\label{eq:thetadef}
\end{equation}
where $E_0$ is the peak field amplitude (in V\,m$^{-1}$), $\omega_0=ck$ the optical angular frequency, and $\hat{\bm e}_\pm=(\hat{\bm e}_s\pm i\,\hat{\bm e}_p)/\sqrt2$ the helicity vectors. Thus $\theta$ is the angle of the polarization plane measured from the s axis toward the p axis, i.e.\ from the s-polarization of the injected carrier. Since $\theta=(\varphi_--\varphi_+)/2$, where $\varphi_\pm$ are the phases of the two helicity components, the phase-velocity difference of \eqnref{eq:dispersion} makes the polarization plane rotate at the rate
\begin{equation}
\frac{d\theta}{dt}=\frac{k}{2}\,\bigl(v_{{\rm ph},+}-v_{{\rm ph},-}\bigr)=\frac{\gag}{2}\,\dot a(t).
\label{eq:rotationrate}
\end{equation}
The overall sign depends on the helicity and time-dependence conventions (we follow Refs.~\cite{Carroll1990,Obata2018}) and on the sign of $\gag$. It is irrelevant here, because only the amplitude of the oscillation at $m_a$ is measured. The carrier enters with $\theta=0$, so $\theta(t)$ is directly the axion-induced rotation. Its p component, $\sin\theta\simeq\theta$, is the signal field in \eqnref{eq:coupledmode}.
Consider light that traverses a single straight path of length $d$ once and is detected at time $t$; it entered at $t-d$ (time of flight $d/c$, equal to $d$ for $c=1$). Because $\lambda_a\gg d$, the light sees the axion field only through its time dependence, and integrating \eqnref{eq:rotationrate} over the transit gives
\begin{equation}
\delta\theta(t)=\int_{t-d}^{t}\frac{\gag}{2}\,\dot a(t')\,dt'
=\frac{\gag}{2}\bigl[a(t)-a(t-d)\bigr]
\simeq\frac{\gag}{2}\,\dot a(t)\,d\quad(m_ad\ll1).
\label{eq:rotationpath}
\end{equation}
The rotation is therefore set by $\dot a$, not by $a$: a static axion field produces no rotation, and only the change of the field during the transit is recorded, independent of the optical frequency. With the rms amplitude $\sqrt{2\rhoDM}$ of $\dot a$ introduced above, the rotation per unit path length, $\gag\sqrt{2\rhoDM}/2$, does not depend on $m_a$; this is the origin of the flat low-mass reach in \figref{fig:fig3}. For $m_a\le10^{-10}$\,eV and $d\le1$\,m, $m_ad\le5\times10^{-4}$, so the last form is exact for our purposes. For a single leg $j$ of the ring, $d=\ell_j$; the round trip and the cavity buildup are treated below; cf.\ Eq.~(10) of Ref.~\cite{Oshima2023}. \Figref{fig:fig2} illustrates the rotation and the polarization basis used throughout.

\paragraph*{Geometric accumulation factor.}
A mirror reflection is a parity operation. It maps a rotation by $+\theta$ about the propagation direction into $-\theta$ about the reflected direction. Equivalently, in the s/p basis an ideal mirror has $r_p/r_s=-1$, a relative phase of $\pi$. Write $\delta_j=(\gag/2)\dot a\,\ell_j$ for the rotation acquired on leg $j$ ($m_a\ell_j\ll1$). Each leg's contribution is then multiplied by $(-1)^{n_j}$, where $n_j$ is the number of reflections between that leg and the end of the round trip.

For a two-mirror cavity, the two legs enter with opposite signs and the round-trip rotation vanishes~\cite{Obata2018}, up to a residual of relative order $(f_a/f_{\rm FSR})^2$ that peaks only at the free spectral range~\cite{DeRocco2018,Nagano2019,Krauss2026}. In the planar bow-tie of \figref{fig:fig1}, with mirrors A, B, C, D, short legs $\overline{AB}=\overline{CD}=l_2$ and crossing long legs $\overline{BC}=\overline{DA}=l_1$, the round trip contains four reflections. The legs therefore alternate in sign:
\begin{equation}
\delta\theta_{\rm rt}=\delta_{AB}-\delta_{BC}+\delta_{CD}-\delta_{DA}=-\gag\,\dot a\,(l_1-l_2).
\end{equation}
Because the number of reflections per round trip is even, $\delta\theta_{\rm rt}$ adds coherently from one round trip to the next. Compared with the naive value $\gag\dot a\,(l_1+l_2)$ for a path of length $L=2(l_1+l_2)$, a fraction
\begin{equation}
\xi=\frac{l_1-l_2}{l_1+l_2}=\frac{1-\sin\alpha}{1+\sin\alpha}
\label{eq:xi}
\end{equation}
accumulates, where $\sin\alpha=l_2/l_1$ and the angle of incidence on every mirror is $\theta_i=45^\circ-\alpha/2$; equivalently, $\xi=\tan^2\theta_i$ [\textcolor{linkcol}{Eq.~(S4)}]. As a check, Ref.~\cite{Oshima2023} gives [its Eq.~(13)] the full transfer function $H_a(\omega)$ from $\delta v_{\rm ph}(t)\equiv(v_{{\rm ph},+}-v_{{\rm ph},-})/2$ (denoted $\delta c$ there) to the rotation of the transmitted beam. Their notation is: $r_{1s},r_{1p}$ for the amplitude reflectivities of the coupling mirrors A and B, and $r_{2s},r_{2p}$ for those of C and D. Take lossless, co-resonant mirrors with $r_{1s}=r_{1p}\equiv r_1$ and $r_{2s}=r_{2p}=1$, so that $1-r_1^2\simeq\pi/\Fin$. The $\omega\to0$ limit of their expression is then
\begin{equation}
|H_a(0)|=\frac{2k\,r_1^2\,(l_1-l_2)}{1-r_1^2}\simeq\frac{2k\,(l_1-l_2)\,\Fin}{\pi}.
\label{eq:Hacheck}
\end{equation}
With $k\,\delta v_{\rm ph}=\gag\dot a/2$, this gives a rotation $\gag\dot a\,(l_1-l_2)\Fin/\pi$. That is exactly $\xi\,(\gag/2)\,\dot a\,\tau$ with $\xi$ from \eqnref{eq:xi} and $\tau=L\Fin/(\pi c)$, $L=2(l_1+l_2)$, i.e.\ the low-frequency limit of \eqnref{eq:dtheta0} below. For the DANCE Act-1 geometry ($l_1=45$\,cm, $l_2=4.7$\,cm), \eqnref{eq:xi} gives $\xi=0.81$ and $\theta_i=42^\circ$, the latter matching the reported angle of incidence.

We adopt the same aspect ratio, $l_2/l_1\simeq0.1$ ($l_1=45.5$\,cm, $l_2=4.5$\,cm, $L=1.0$\,m, $\theta_i\simeq42^\circ$), so that
\begin{equation}
\xi\simeq0.82.
\end{equation}
Increasing $\xi$ toward unity requires $l_2/l_1\to0$, i.e.\ $\theta_i\to45^\circ$. That trade is unfavourable, because the s--p phase splitting of dielectric coatings grows with the angle of incidence and makes co-resonance (\secref{sec:coresonance}) harder. The deviations of the mirrors' s--p phases from the ideal value $\pi$, summed over the round trip, are precisely what produce the splitting $\dnu$ discussed below. The opposite trade is also closed. Since $(1-\sin\alpha)/(1+\sin\alpha)=\tan^2\theta_i$, \eqnref{eq:xi} reads $\xi=\tan^2\theta_i$, so near-normal incidence suppresses the signal as $\theta_i^2$ (\textcolor{linkcol}{Eq.~(S4)}, \textcolor{tabcol}{Table~S1}). More generally, any closed ring has $\xi=|\sum_k(-1)^k\ell_k|/\sum_k\ell_k$ (\textcolor{linkcol}{Eq.~(S3)}). This excludes near-normal and folded multipass geometries, which would otherwise remove the s--p splitting.

\paragraph*{Coupled-mode model.}
Let $A_s(t)$ and $A_p(t)$ be the slowly varying intracavity field amplitudes of the s- and p-polarized modes. Both are normalized so that $|A_{s,p}|^2$ is the intracavity photon number. The carrier is injected in s, so $|A_p|\ll|A_s|$. The Jones vector $J=(A_s,A_p)^{\rm T}$ lives in the two-dimensional transverse space spanned by $\hat{\bm e}_s$ and $\hat{\bm e}_p$, perpendicular to $\hat{\bm k}$. The Pauli matrices $\sigma_{x,y,z}$ act on this space, written in the $(\hat{\bm e}_s,\hat{\bm e}_p)$ basis; their labels do not refer to spatial axes, and in particular $\sigma_z$ is unrelated to $\hat{\bm k}$. They correspond instead to the axes of the Poincar\'e sphere through the Stokes parameters $S_1=J^\dagger\sigma_zJ=|A_s|^2-|A_p|^2$ (s versus p), $S_2=J^\dagger\sigma_xJ=2\,\mathrm{Re}(A_s^*A_p)$ (linear at $\pm45^\circ$) and $S_3=J^\dagger\sigma_yJ=2\,\mathrm{Im}(A_s^*A_p)$ (circular). A rotation of the polarization plane by $\theta$, from $\hat{\bm e}_s$ toward $\hat{\bm e}_p$, acts on $J$ as
\begin{equation}
R(\theta)=e^{-i\theta\sigma_y}=\begin{pmatrix}\cos\theta&-\sin\theta\\ \sin\theta&\cos\theta\end{pmatrix}.
\label{eq:Rtheta}
\end{equation}
In the helicity basis of \eqnref{eq:thetadef}, with components $A_\pm=(A_s\mp iA_p)/\sqrt2$, the same operator is diagonal, $R(\theta)=\mathrm{diag}(e^{-i\theta},e^{+i\theta})=e^{-i\theta\sigma_z}$, in agreement with \eqnref{eq:thetadef}. $R(\theta)$ is an element of SU(2) and, being real in the linear basis, of its SO(2) subgroup. On the Poincar\'e sphere it is a rotation by $2\theta$ about the $S_3$ (circular) axis, the familiar spinor half-angle. By contrast, an s--p retardance $\Delta_p$ is generated by $\sigma_z$ in the linear basis, a rotation about the $S_1$ axis: it converts rotation into ellipticity and takes the dynamics out of this subgroup (see ``Effect of s--p detuning'' below). With \eqnref{eq:rotationrate}, the two modes obey
\begin{align}
\dot A_s&=-\frac{\kappa_s}{2}A_s-\xi\frac{\gag}{2}\dot a(t)\,A_p+\sqrt{\kappa_{1,s}}\,A_{s,1}^{\rm in}(t),
\label{eq:cm_s}\\
\dot A_p&=-\Bigl(\frac{\kappa_p}{2}-i\Delta_p\Bigr)A_p+\xi\frac{\gag}{2}\dot a(t)\,A_s+\sum_j\sqrt{\kappa_{j,p}}\,A_{p,j}^{\rm in}(t).
\label{eq:coupledmode}
\end{align}
These are the Heisenberg--Langevin equations of the two modes in the frame rotating at the laser frequency~\cite{Gardiner1985}, with the round-trip rotation of \eqnref{eq:Rtheta}, $\delta\theta_{\rm rt}=\xi(\gag/2)\dot a\,L$ [\textcolor{linkcol}{Eq.~(S3)}], entered as the time-dependent beam-splitter coupling $H_{\rm int}=i\hbar\,\xi(\gag/2)\dot a\,(A_p^\dagger A_s-A_s^\dagger A_p)$ (derivation in \textcolor{linkcol}{Sec.~S-A.3}). Here $\kappa_{s,p}=2\pi c/(L\Fin_{s,p})$ are the energy decay rates (full linewidths) of the two modes, and $L$ is the round-trip length. $\Delta_p=2\pi\dnu$ is the detuning of the p resonance from the s resonance, to which the laser is locked. $\kappa_{j,s}$ and $\kappa_{j,p}$ are the partial decay rates of each mode through port $j$: the input coupler A ($j=1$), the output coupler B ($j=2$) of \figref{fig:fig1}, and intracavity scattering, absorption and the transmission of the high reflectors, treated as a third, unobserved port ($j=\mathrm{loss}$) through which only vacuum enters, with $\kappa_p=\kappa_{1,p}+\kappa_{2,p}+\kappa_{{\rm loss},p}$ and likewise for s. The s and p rates differ in general, because the coating reflectivities differ for the two polarizations. $A_{s,1}^{\rm in}$ is the carrier injected through A ($j=1$ in \figref{fig:fig1}), and $A_{p,j}^{\rm in}$ are the p-polarized fields entering through port $j$: the squeezed vacuum at $j=1$, which enters through the input PBS and A (\figref{fig:fig1}), and unsqueezed vacuum at $j=2$ and $j=\mathrm{loss}$. The second term on the right-hand side of \eqnref{eq:cm_s}, $-\xi(\gag/2)\dot a\,A_p$, describes back-conversion of the signal into the carrier. Relative to the decay term $(\kappa_s/2)A_s$, it is of order $[\xi(\gag/2)\dot a\,\tau]\,|A_p/A_s|\sim\delta\theta^2\lesssim10^{-22}$, since both factors are of the order of the rotation angle. This is the $1-\cos\theta\simeq\theta^2/2$ depletion of the carrier. We drop it. For a constant (locked) input and times $t\gg2/\kappa_s$, the carrier then reaches the steady state $\dot A_s=0$, so
\begin{equation}
A_s=\frac{2\sqrt{\kappa_{1,s}}}{\kappa_s}\,A_{s,1}^{\rm in}
\label{eq:As}
\end{equation}
is a constant, undepleted carrier. Slow technical fluctuations of $A_{s,1}^{\rm in}$ are followed by $A_s$ and cancel to first order in the ratio $A_p/A_s$ used below.

Carrier and signal leave through the same coupler, with output fields $\sqrt{\kappa_{2,s}}A_s$ and $\sqrt{\kappa_{2,p}}A_p$. The polarization rotation of the transmitted beam is therefore $\delta\theta_{\rm out}=\sqrt{\kappa_{2,p}/\kappa_{2,s}}\,A_p/A_s$, which reduces to $A_p/A_s$ for polarization-independent couplers ($\kappa_{2,p}=\kappa_{2,s}$, assumed below; cf.\ the prefactor of Eq.~(13) in Ref.~\cite{Oshima2023}), where $A_p$ here denotes the axion-driven (signal) part. In the Fourier domain ($e^{-i\Omega t}$),
\begin{equation}
\delta\theta_{\rm out}(\Omega)=H(\Omega)\,\frac{\gag}{2}\,a(\Omega),\qquad
H(\Omega)=\frac{-i\Omega\,\xi}{\kappa_p/2-i(\Omega+\Delta_p)}.
\label{eq:transfer}
\end{equation}
For exact co-resonance ($\Delta_p=0$) the rotation amplitude at $\Omega=m_a$ is
\begin{equation}
\delta\theta_0=\xi\,\frac{\gag}{2}\sqrt{2\rhoDM}\;\frac{\tau}{\sqrt{1+(m_a\tau)^2}},
\qquad \tau\equiv\frac{2}{\kappa_p}=\frac{L\Fin_p}{\pi c}.
\label{eq:dtheta0}
\end{equation}
Below the cavity pole, $f_{\rm pole}=1/(2\pi\tau)$, the rotation grows with the storage time and does not depend on $m_a$. Above the pole it saturates at $\xi\gag a_0/2$, where $a_0=\sqrt{2\rhoDM}/m_a$ is the field amplitude of \eqnref{eq:axionfield}. Numerically, for $L=1$\,m, $\Fin_p=10^4$ and $\rhoDM=0.3$\,GeV\,cm$^{-3}$:
\begin{equation}
\delta\theta_0\simeq1.7\times10^{-12}\,\mathrm{rad}\;\xi\left(\frac{\gag}{10^{-10}\,\mathrm{GeV^{-1}}}\right)\left(\frac{\tau}{10.6\,\mu\mathrm{s}}\right),
\end{equation}
and $f_{\rm pole}=15$\,kHz ($m_a\simeq6\times10^{-11}$\,eV).

\paragraph*{Effect of s--p detuning.}
For $|\Delta_p|\gg\kappa_p/2$ and $m_a\ll|\Delta_p|$, \eqnref{eq:transfer} gives $|H|\simeq\xi m_a/|\Delta_p|$, a suppression by $\kappa_p/(2|\Delta_p|)$ relative to co-resonance. A residual enhancement survives only near $m_a\simeq|\Delta_p|$~\cite{Oshima2023}. Full low-mass sensitivity therefore requires
\begin{equation}
|\dnu|\ll\frac{\kappa_p}{4\pi}=\frac{\mathrm{FSR}}{2\Fin_p}.
\label{eq:coresreq}
\end{equation}
For FSR $=300$\,MHz the half-linewidth is 15\,kHz (1.5\,kHz) for $\Fin_p=10^4$ ($10^5$). At the 10\% level this requires $|\dnu|\lesssim1.5$\,kHz (150\,Hz), three to four orders of magnitude tighter than the splitting observed in DANCE Act-1.

%=====================================================================
\section{Comb-referenced co-resonance}
\label{sec:coresonance}
%=====================================================================
The splitting $\dnu=\mathrm{FSR}\,\Delta\phi_{sp}/(2\pi)$, mod FSR, is set by $\Delta\phi_{sp}(\lambda)\equiv\sum_{j=1}^{4}(\phi_{p,j}-\phi_{s,j}-\pi)$, the summed deviation of the four coatings' s--p reflection phases from the ideal value $\pi$ (\secref{sec:theory}) at their angles of incidence. Because $\Delta\phi_{sp}$ is dispersive, a coating can be designed so that it crosses zero near the operating wavelength $\lambda^\ast\simeq1542$\,nm. Tuning $\lambda$ then nulls $\dnu$~\cite{Kume2025,Kuramoto2025}. Our protocol:
\begin{enumerate}
\item The 1542\,nm laser (1\,Hz linewidth) is locked to the s resonance by Pound--Drever--Hall (PDH)~\cite{Drever1983}. Its beat note with an optical frequency comb~\cite{Udem2002} is held at a set point by a slow servo acting on the cavity, through a piezo-actuated mirror in Stage~1 and the spacer temperature in Stage~2 [block~(i) of \figref{fig:fig1}]. The laser frequency is thereby defined absolutely by the comb.
\item An electro-optic modulator (EOM$_2$) places weak p-polarized sidebands at radio-frequency offsets $\pm f_m$, and $f_m$ is servoed so that one of them sits on the p resonance, detected in reflection. Then $f_m$ (mod FSR) equals $|\dnu|$ and is counted against the comb's RF reference with sub-Hz resolution. The sign of $\dnu$ follows from a small step of the set point and the known dispersion $d\dnu/d\lambda$; alternatively, a single-sideband shifter such as a double-pass acousto-optic modulator can replace EOM$_2$.
\item A slow servo steers $\lambda$ toward $\dnu=0$ by moving that set point; the cavity and the PDH-locked laser follow, and steps beyond one FSR are made by relocking to a neighbouring longitudinal mode. In Stage~3, where the spacer is at its zero-expansion point, the coating temperature, which shifts $\dnu$ directly at $\simeq30$\,kHz\,K$^{-1}$ (\textcolor{linkcol}{Sec.~S-D}), serves as the fine actuator. A comb-calibrated wavelength scan measures, in situ, the round-trip (summed) phase $\Delta\phi_{sp}(\lambda)$ and its dispersion $d\dnu/d\lambda$. These data fix only the sum over the four mirrors. The individual mirror contributions would require a separate measurement, for example exchanging mirrors with different coatings as in Ref.~\cite{Oshima2023}. At co-resonance they are not needed. In a round-trip Jones model, redistributing the phase among the mirrors at fixed $\Delta\phi_{sp}=0$ changes the amplitude-quadrature response only at second order in the per-mirror deviations $\phi_j$: by $\lesssim2\times10^{-3}$ for $|\phi_j|\lesssim0.04$\,rad, i.e.\ 2\,MHz at FSR $=300$\,MHz, comparable to the coating errors of Ref.~\cite{Oshima2023}. A first-order component appears only in the orthogonal quadrature, which is not read out. The 11\% calibration systematic of Ref.~\cite{Oshima2023}, which came from how a 2.5\,MHz total splitting was shared between mirror pairs, is therefore suppressed by co-resonance itself rather than by a per-mirror measurement.
\end{enumerate}
\paragraph*{Dispersion and tuning range.} For quarter-wave coatings at $\theta_i=42^\circ$, a transfer-matrix model gives $d\dnu/d\lambda=0.63$\,MHz\,nm$^{-1}$ for the four-mirror ring with GaAs/AlGaAs (124\,K) and 0.52\,MHz\,nm$^{-1}$ with Ta$_2$O$_5$/SiO$_2$ (\textcolor{linkcol}{Eq.~(S22)}). A uniform layer-thickness error of 0.1\% leaves $\dnu\simeq1$\,MHz (AlGaAs; 0.8\,MHz for Ta$_2$O$_5$/SiO$_2$), which is nulled by tuning 1.5\,nm. The 2.5\,MHz splitting of DANCE Act-1 corresponds to a 0.31\% error in its Ta$_2$O$_5$/SiO$_2$ coatings. We therefore specify a tuning range of $\pm5$\,nm. Alternatively, the coating run is pre-selected to $\lambda^\ast=1542\pm0.5$\,nm, which the thermal tuning of a fiber laser covers. The splitting depends on the laser frequency with a coefficient of only $5\times10^{-6}$, so the frequency stability needed for co-resonance is trivially met. The coating temperature must instead be held to a few mK (30\,kHz\,K$^{-1}$ for AlGaAs; \textcolor{linkcol}{Sec.~S-D}).
\paragraph*{Comb coverage.} The laser at 1542\,nm lies within the fundamental spectrum of an Er:fiber frequency comb (centred near 1.56\,$\mu$m), so it is referenced by a direct beat with a comb mode. The 771\,nm SHG light, which pumps the squeezer and the amplifier, is phase-locked to the laser and needs no separate referencing.
The p-probe sideband is switched off during science data, or placed outside the analysis band, so that it adds no p-port noise.

%=====================================================================
\section{Readout: homodyne, squeezing, and parametric amplification}
\label{sec:readout}
%=====================================================================
\paragraph*{Why a linear readout in this mass range.}
The axion signal is a pair of p-polarized sidebands at $\omega_0\pm m_a$, with photon flux $\dot N_p=|\delta\theta_0|^2\dot N$. Here $\dot N=P_{\rm out}/\hbar\omega_0$ is the flux of the transmitted s-polarized carrier. All powers $P_{\rm in}$, $P_{\rm out}$ refer to this carrier, with
\begin{equation}
P_{\rm out}=T_{\rm cav}P_{\rm in},\qquad T_{\rm cav}=\frac{4\kappa_{1,s}\kappa_{2,s}}{(\kappa_{1,s}+\kappa_{2,s}+\kappa_{{\rm loss},s})^2}
\label{eq:Tcav}
\end{equation}
on resonance, where $\kappa_{j,s}$ are the s-mode port rates. For a lossless, impedance-matched cavity ($\kappa_{{\rm loss},s}=0$, $\kappa_{1,s}=\kappa_{2,s}$), $T_{\rm cav}=1$ and $P_{\rm out}=P_{\rm in}$. DANCE Act-1 achieved $T_{\rm cav}\simeq0.63$ for its s-polarized carrier~\cite{Oshima2023}. The p-polarized input port carries no carrier, only vacuum or squeezed vacuum. Its mean power is negligible: $\sinh^2r\simeq2$ photons s$^{-1}$\,Hz$^{-1}$ for 10\,dB, i.e.\ about 0.3\,fW over a kHz band (0.3\,pW over a MHz). For $P_{\rm out}=1$\,W and $\delta\theta_0=1.4\times10^{-12}$\,rad ($\gag=10^{-10}$\,GeV$^{-1}$, $\xi=0.82$), $\dot N_p\approx1.6\times10^{-5}$\,s$^{-1}$. A counting measurement would need a background well below this. However, any static leakage of the carrier into the p port, for example through polarizer extinction $\epsilon$ or mirror birefringence, delivers $\epsilon\dot N\approx8\times10^{12}$\,s$^{-1}$ for $\epsilon=10^{-6}$. For $m_a\lesssim10^{-11}$\,eV that leakage lies only Hz--kHz from the signal, so it cannot be removed by optical filter cavities. At higher masses ($m_a\gtrsim10^{-10}$\,eV, offsets $\gtrsim$ tens of kHz), the carrier can be filtered. There, photon counting with low-dark-rate detectors has been shown to outperform even squeezed heterodyne readout~\cite{Yu2024}, so the two schemes are complementary across the mass axis. Squeezed vacuum would also add $\sinh^2 r$ photons per mode. We therefore measure the p-mode amplitude quadrature linearly. The response is first order in $\delta\theta_0$, and the vacuum fluctuations of that quadrature can be reduced by squeezing.

\paragraph*{Homodyne readout.}
A polarizing beam splitter (PBS) separates the transmitted p port (\figref{fig:fig1}). The p field is optionally amplified (below), then interfered on a balanced homodyne detector with a local oscillator (LO). The LO is picked off from the transmitted s carrier and phase-locked to the amplitude quadrature. This makes the measurement equivalent to the DANCE readout~\cite{Oshima2023}, which mixes a controlled p reference into the analyzer port. Here the LO is separated from the signal path so that it is compatible with squeezing and amplification. The one-sided amplitude spectral density of the rotation-equivalent quantum noise is
\begin{equation}
\sqrt{S_\theta}=\sqrt{\frac{S_{\rm sqz}}{2\eta\dot N}},
\qquad
S_{\rm sqz}=1-\eta_{\rm tot}+\eta_{\rm tot}\,e^{-2r},
\label{eq:shot}
\end{equation}
where $\eta$ is the detection efficiency and $\eta_{\rm tot}$ the end-to-end efficiency of the squeezed field. Without squeezing $S_{\rm sqz}=1$. With this one-sided convention, a static rotation averaged over a time $T$ has uncertainty $\sqrt{S_\theta/2T}=1/(2\sqrt{\eta\dot NT})$, the standard $N$-photon polarimetric limit. For 1\,W at 1542\,nm and $\eta=0.9$, $\sqrt{S_\theta}=2.7\times10^{-10}$\,rad\,Hz$^{-1/2}$.

\paragraph*{Squeezed-vacuum injection.}
Squeezed vacuum at $\omega_0$ comes from a degenerate, sub-threshold optical parametric oscillator (OPO), PPKTP pumped at 771\,nm. The 771\,nm pump is generated by second-harmonic generation (SHG) of the same laser. It is injected into the empty p input port of the ring cavity, collinear with the s carrier [block~(ii) of \figref{fig:fig1}]. Within the cavity linewidth the injected field is transmitted to the readout port with efficiency $T(\Omega)=4\kappa_{1,p}\kappa_{2,p}/[\kappa_p^2+4(\Omega+\Delta_p)^2]$. Beyond the linewidth the readout port instead sees vacuum entering from the output side. Effective squeezing therefore again requires co-resonance, \eqnref{eq:coresreq}. It is confined to $|\Omega|\lesssim\kappa_p/2$, which coincides with the band of maximum signal. Sources at 1550\,nm have demonstrated 13\,dB from 12\,mW of pump~\cite{Schoenbeck2020}, and 11.5\,dB from 10\,kHz down to below 1\,Hz~\cite{Meylahn2022}, covering $4\times10^{-15}\lesssim m_a\lesssim4\times10^{-11}$\,eV. Low-frequency operation requires an unseeded OPO with coherent-control locking~\cite{McKenzie2004}.

\paragraph*{Intrinsic loss and the choice of readout port.}
Mirror scatter and absorption add a decay rate $\kappa_{\rm loss}$ through which unsqueezed vacuum enters the p mode. Write $\ell=\kappa_{\rm loss}L/c$ for the intrinsic round-trip loss. On resonance this vacuum reaches the detector with the same cavity response as the signal. As a result, the best on-resonance signal-to-noise ratio is $\propto1/\ell$ for \emph{any} injected squeezing. It is reached by a single-port \emph{reflection} readout at critical coupling, where the p field leaving the input coupler is picked off by a PBS (\textcolor{linkcol}{Eq.~(S15)}). The transmission readout of \figref{fig:fig1} reaches at most 0.5--0.6 of this. The practical consequence depends on the stage. In Stage~1 the couplers dominate the linewidth ($\Fin=10^4$, $\ell\simeq20$\,ppm, $T_{\rm cav}=0.94$), so injected squeezing survives and improves the reach as in \tabref{tab:params}. At $\Fin\gtrsim10^5$ the linewidth is loss-dominated. Stages~2 and 3 therefore use reflection readout at critical coupling, and the injected squeezing improves the reach only above the cavity pole, by about a factor of 2 at $m_a=10^{-11}$\,eV. This is the optical analogue of the bandwidth gain of the microwave squeezed-state receiver~\cite{Malnou2019,Backes2021} (\textcolor{figcol}{Fig.~S1}, \textcolor{tabcol}{Table~S2}). A bichromatic local oscillator offers no advantage for the broadband search. In the critically coupled reflection readout, however, an offset bichromatic local oscillator costs only $10\log_{10}(1+V_0)=0.4$\,dB, because the image sidebands carry the injected squeezing. It is therefore a useful tool for following up a candidate away from electronic $1/f$ noise (\textcolor{linkcol}{Sec.~S-B.5}, \textcolor{linkcol}{Eq.~(S25)}).

\paragraph*{Phase-sensitive amplification before loss.}
Let $\eta_1$ be the efficiency between the cavity and the amplifier and $\eta_2$ that between the amplifier and the photodiodes. A phase-sensitive amplifier (PSA; \figref{fig:fig1}) with quadrature gain $G$ on the p port turns the downstream efficiency into
\begin{equation}
\eta_{\rm eff}=\eta_1\,\frac{G\eta_2}{G\eta_2+1-\eta_2}\xrightarrow{G\gg1}\eta_1.
\end{equation}
Detector and mode-matching losses then become negligible, as in SU(1,1) interferometry~\cite{Yurke1986}. This is the optical counterpart of the microwave squeezed-state receiver~\cite{Malnou2019,Backes2021}. A PPLN waveguide amplifier is suitable, since $G\sim10$\,dB is sufficient~\cite{Kashiwazaki2023}.

%=====================================================================
\section{Projected sensitivity}
\label{sec:sensitivity}
\begin{figure}[t]
\includegraphics[width=\columnwidth]{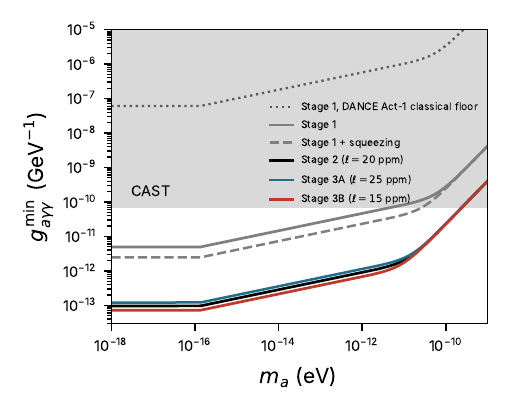}
\caption{\label{fig:fig3}Projected 1\,yr reach of the stages of \tabref{tab:params} ($\rhoDM=0.3$\,GeV\,cm$^{-3}$, $\xi=0.82$, $\eta=0.9$, exact co-resonance), from the input--output model of \textcolor{linkcol}{Sec.~S-B}. Stage~1: transmission readout without (solid) and with (dashed) squeezing. Stages~2 and 3: reflection readout at critical coupling with 10\,dB injected. The dotted curve is Stage~1 with the classical noise floor measured by DANCE Act-1 at 5\,Hz, $3.4\times10^{-6}$\,rad\,Hz$^{-1/2}$~\cite{Oshima2023}, taken as frequency independent. The shaded region is excluded by CAST~\cite{CAST2017}. Astrophysical bounds are discussed in \secref{sec:sensitivity} and not shown.}
\end{figure}

%=====================================================================
Equating $\delta\theta_0$ to the noise after an observation time $T$ gives
\begin{equation}
\gag^{\min}\simeq\frac{2\,\delta\theta_{\min}}{\xi\sqrt{2\rhoDM}}\frac{\sqrt{1+(m_a\tau)^2}}{\tau},\qquad
\delta\theta_{\min}=\sqrt{\frac{2S_\theta}{T_{\rm eff}}},
\label{eq:gmin}
\end{equation}
where $\delta\theta_{\min}$ is the rotation amplitude whose power in a single Fourier bin equals the mean noise power (SNR $=1$ for a sinusoid of unknown phase), and $T_{\rm eff}^{1/2}=T^{1/2}$ for $T<\tau_c$ and $(T\tau_c)^{1/4}$ otherwise~\cite{Obata2018,Nakatsuka2022,Krauss2026}. As a check, \eqnref{eq:gmin} with the benchmark parameters of Ref.~\cite{Obata2018} ($L=1$\,m, $\Fin=10^4$, 100\,W, 1550\,nm, $\xi=\eta=1$, 1\,yr) gives $3.7\times10^{-13}$\,GeV$^{-1}$ at low mass, compared with their $3\times10^{-13}$\,GeV$^{-1}$. Final limits will use the stochastic likelihood of \secref{sec:analysis}.
Equation~(\ref{eq:gmin}) assumes a lossless two-port cavity. We evaluate all stages with the input--output model of \textcolor{linkcol}{Sec.~S-B}, which includes the intrinsic loss $\ell$ and the full frequency dependence of the injected squeezing. \tabref{tab:params} lists the staged parameters, and \figref{fig:fig3} shows the projected reach for $T=1$\,yr, $\xi=0.82$ and $\eta=0.9$.

\begin{table*}[t]
\caption{\label{tab:params}Staged parameters ($L=1$\,m, $\lambda=1542$\,nm, $\xi=0.82$, $\eta=0.9$, $T=1$\,yr) and projected reach. $P_{\rm in}$ is the s-polarized carrier power, $\ell$ the intrinsic round-trip loss, $P_{\rm circ}$ the circulating power. The beam radius $w$ keeps the peak intensity on the mirrors at or below 5\,MW\,cm$^{-2}$. Readout (T): transmission, as in \figref{fig:fig1}; (R): reflection at critical coupling (\secref{sec:readout}). Squeezing is the level detected on resonance; Stages 2 and 3 inject 10\,dB, which acts only above the cavity pole. $\sqrt{S_\rho}$ is the allowed classical rotation per round trip (\textcolor{linkcol}{Eq.~(S18)}). Stage~3A/3B: crystalline mirrors with the losses demonstrated in 2026~\cite{Lee2026} and the best reported losses~\cite{Cole2016} (\textcolor{linkcol}{Sec.~S-C}).}
\begin{ruledtabular}
\begin{tabular}{lccccc}
 & Stage 1 & Stage 1+sqz & Stage 2 & Stage 3A & Stage 3B\\
\hline
Spacer, temperature & mounts, 295\,K & mounts, 295\,K & monolithic, 295\,K & monolithic Si, 124\,K & monolithic Si, 124\,K\\
Mirrors & dielectric & dielectric & dielectric & AlGaAs & AlGaAs\\
Intrinsic loss $\ell$ & 20\,ppm & 20\,ppm & 20\,ppm & 25\,ppm & 15\,ppm\\
Readout & T & T & R & R & R\\
Carrier power $P_{\rm in}$ & 1\,W & 1\,W & 10\,W & 10\,W & 10\,W\\
$\Fin_s=\Fin_p$ & $10^4$ & $10^4$ & $1.57\times10^5$ & $1.25\times10^5$ & $2.09\times10^5$\\
$P_{\rm circ}$ & 3.1\,kW & 3.1\,kW & 500\,kW & 400\,kW & 670\,kW\\
Beam radius $w$ & 0.4\,mm & 0.4\,mm & 2.5\,mm & 2.3\,mm & 2.9\,mm\\
Intensity (MW/cm$^2$) & 1.2 & 1.2 & 5 & 5 & 5\\
Cavity pole & 15\,kHz & 15\,kHz & 950\,Hz & 1.2\,kHz & 720\,Hz\\
Co-resonance tolerance $|\dnu|$ & 1.5\,kHz & 1.5\,kHz & 95\,Hz & 120\,Hz & 72\,Hz\\
Squeezing (detected, on resonance) & 0 & 6\,dB & 0 & 0 & 0\\
$\sqrt{S_\rho}$ (rad\,Hz$^{-1/2}$) & $8.7\times10^{-14}$ & $4.3\times10^{-14}$ & $1.7\times10^{-15}$ & $2.1\times10^{-15}$ & $1.3\times10^{-15}$\\
$\gag^{\min}$, $m_a\le10^{-16}$\,eV & $4.9\times10^{-12}$ & $2.5\times10^{-12}$ & $9.5\times10^{-14}$ & $1.2\times10^{-13}$ & $7.2\times10^{-14}$\\
$\gag^{\min}$, $m_a=10^{-12}$\,eV & $4.6\times10^{-11}$ & $2.3\times10^{-11}$ & $9.0\times10^{-13}$ & $1.1\times10^{-12}$ & $6.7\times10^{-13}$\\
$\gag^{\min}$, $m_a=10^{-11}$\,eV & $8.3\times10^{-11}$ & $4.3\times10^{-11}$ & $2.0\times10^{-12}$ & $2.4\times10^{-12}$ & $1.7\times10^{-12}$\\
\end{tabular}
\end{ruledtabular}
\end{table*}

Three features shape the design. First, the role of squeezing changes between the stages. In Stage~1 the couplers set the linewidth, and 6\,dB of squeezing halves the reach. From Stage~2 on, intrinsic loss sets the linewidth. The finesse is then raised to the loss limit, $\Fin=2\pi/2\ell$, and squeezing helps only above the pole (\secref{sec:readout}). A lossless idealization of Stage~2 ($\Fin=10^5$, 10\,dB detected) would give $4.7\times10^{-14}$\,GeV$^{-1}$. With $\ell=20$\,ppm the transmission readout of \figref{fig:fig1} gives $1.7\times10^{-13}$\,GeV$^{-1}$, and the reflection readout $9.5\times10^{-14}$\,GeV$^{-1}$ (\textcolor{tabcol}{Table~S2}).

Second, the useful circulating power is limited by the optical intensity on the mirrors, through coating absorption, thermal lensing and damage. For Stage~1 we adopt the DANCE Act-1 mirror geometry: four concave mirrors with 1\,m radius of curvature and a beam diameter of $\simeq800\,\mu$m on the mirrors ($w\simeq0.4$\,mm)~\cite{Oshima2023}. The peak intensity is then $2P_{\rm circ}/(\pi w^2)\simeq1.2$\,MW\,cm$^{-2}$, below the 4.7\,MW\,cm$^{-2}$ at which LIDA operated and reported intensity-related effects in its cavity~\cite{Heinze2024}. Stages~2 and 3 circulate 0.4--0.7\,MW. Holding $\le5$\,MW\,cm$^{-2}$ requires $w=2.3$--2.9\,mm, i.e.\ Rayleigh ranges of 10--17\,m in a 1\,m ring: nearly planar mirrors operated close to the edge of the stability region. A rigid monolithic spacer is the natural way to hold such a geometry. Thermal loading favours silicon substrates already in Stage~2. With $\lesssim1$\,ppm coating absorption, each mirror absorbs about 0.5\,W, which heats a fused-silica substrate by $\simeq40$\,K but a silicon substrate by only 0.4\,K at 295\,K and 0.1\,K at 124\,K. Two-photon absorption in GaAs coatings, which matters for Stage~3, is only 0.14\,ppm per reflection at 5\,MW\,cm$^{-2}$, because the s-polarized carrier has a field node at the coating surface (\textcolor{linkcol}{Eq.~(S17)}). %TODO: mirror radii of curvature (astigmatism at 42 deg) for the large-mode Stage-2/3 geometry.

Third, at DANCE Act-1's classical floor the Stage-1 apparatus would reach only $6\times10^{-8}$--$6\times10^{-7}$\,GeV$^{-1}$ for $10^{-16}\le m_a\le10^{-12}$\,eV (\figref{fig:fig3}). The projections above therefore stand or fall on the technical-noise program of \secref{sec:technical}.

\begin{figure*}[t]
\includegraphics[width=0.82\textwidth]{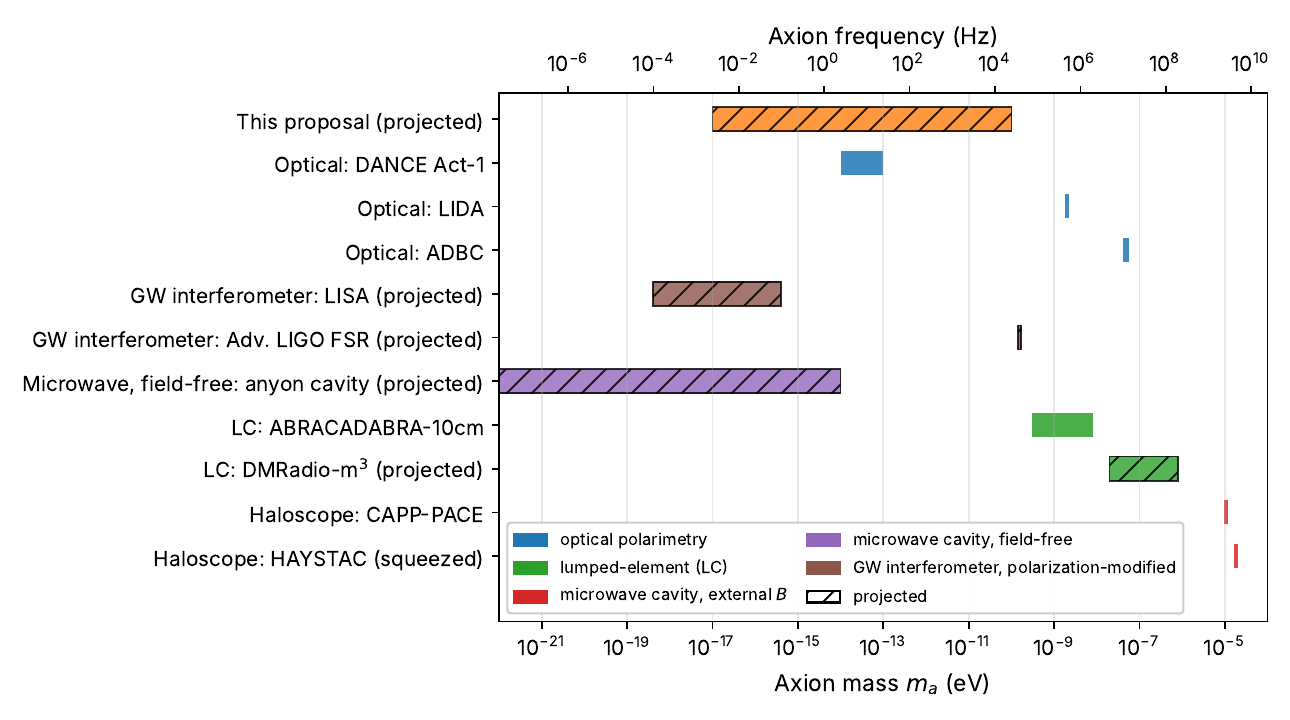}
\caption{\label{fig:fig4}Axion-mass coverage of this proposal compared with published searches. Optical polarimetry (blue): DANCE Act-1~\cite{Oshima2023}, LIDA~\cite{Heinze2024}, ADBC~\cite{Pandey2024}. Lumped-element LC circuits (green): ABRACADABRA-10\,cm~\cite{Ouellet2019,Salemi2021} and DMRadio-m$^3$ (projected)~\cite{Brouwer2022}. Microwave cavity haloscopes with an external magnetic field (red): CAPP-PACE~\cite{Kwon2021} and HAYSTAC with its squeezed-state receiver~\cite{Backes2021}. Field-free microwave cavity (purple): twisted anyon cavity with helical bulk modes (projected)~\cite{Bourhill2023}. Gravitational-wave interferometers with polarization-sensitive modifications (brown, projected): LISA in its science band~\cite{Gue2025,Yao2025,Krauss2026} and the free-spectral-range resonance of Advanced LIGO~\cite{Nagano2019,Krauss2026}. Hatched bars are projections; the orange bar is the range considered here, whose coupling reach is shown in \figref{fig:fig3}. The bars indicate mass ranges only, not sensitivity; windows narrower than 0.08 decade are widened for visibility. The top axis gives the axion frequency $f_a=m_ac^2/h$.}
\end{figure*}

\Figref{fig:fig4} places the mass range of this work, $10^{-17}\lesssim m_a\lesssim10^{-10}$\,eV (axion frequencies from mHz to $\sim$24\,kHz), among the published searches. It spans about seven decades below the lumped-element range of ABRACADABRA-10\,cm~\cite{Ouellet2019,Salemi2021} and DMRadio-m$^3$~\cite{Brouwer2022}, and it contains the 24\,h window of DANCE Act-1~\cite{Oshima2023}. The upper edge is set by the cavity pole and the classical band of the readout (\figref{fig:fig3}). Above it, LIDA~\cite{Heinze2024} and ADBC~\cite{Pandey2024} probe narrow optical windows, and microwave haloscopes such as CAPP-PACE~\cite{Kwon2021} and HAYSTAC~\cite{Backes2021} work in the $\mu$eV range.

Gravitational-wave interferometers offer a complementary route in and near this mass range, as reviewed in Ref.~\cite{Krauss2026} (\figref{fig:fig4}). With a polarization-sensitive optical bench, LISA would cover $4\times10^{-19}\lesssim m_a\lesssim4\times10^{-16}$\,eV with a realistic reach of $\sim3\times10^{-13}$\,GeV$^{-1}$ near $10^{-17}$\,eV~\cite{Gue2025,Yao2025,Krauss2026}. In that window the Stage-2 and Stage-3 projections are 2.5--4 times lower. Ours, however, presuppose the classical-noise suppression of \secref{sec:technical}, whereas the LISA figure includes its optical-metrology noise model. The linear arm cavities of Advanced LIGO suppress the signal by $(f_a/f_{\rm FSR})^2$ below their free spectral range, which is the mirror-reflection cancellation that gives $\xi=0$ for a linear cavity (\secref{sec:theory}). Advanced LIGO therefore reaches $\sim10^{-14}$\,GeV$^{-1}$ only in a narrow resonance at $m_a=1.56\times10^{-10}$\,eV and $\sim8\times10^{-13}$\,GeV$^{-1}$ near $3\times10^{-13}$\,eV~\cite{Nagano2019,Krauss2026}.

Astrophysical bounds are stronger than CAST at these masses. Magnetic-white-dwarf polarization gives $\gag\lesssim5.5\times10^{-12}$\,GeV$^{-1}$~\cite{Dessert2022}. Chandra spectroscopy of NGC~1275 gives $(6$--$8)\times10^{-13}$\,GeV$^{-1}$ for $m_a<10^{-12}$\,eV, depending on the model of the intracluster magnetic field~\cite{Reynolds2020}. Stage~1 thus reaches the white-dwarf level for $m_a\lesssim10^{-16}$\,eV (and for $m_a\lesssim3\times10^{-15}$\,eV with squeezing), and Stages~2 and 3 fall below the NGC~1275 bound for $m_a\lesssim10^{-13}$\,eV (\tabref{tab:params}). A laboratory measurement there tests the same coupling without astrophysical modeling~\cite{Krauss2026}.

%=====================================================================
\section{Stage 3: cryogenic monolithic silicon ring}
\label{sec:stage3}
%=====================================================================
Cryogenic single-crystal silicon cavities at 1542\,nm are the most stable optical references available~\cite{Kessler2012,Matei2017,Zhang2017}. Substrate-transferred GaAs/Al$_{0.92}$Ga$_{0.08}$As crystalline coatings~\cite{Cole2013} now outperform dielectric coatings on such cavities. A 6\,cm Si cavity at 17\,K reaches $\Fin=4.7\times10^5$ with $\approx5$\,ppm loss per mirror~\cite{Lee2026}. Stage~3 transfers this platform to the axion polarimeter. It keeps the bow-tie geometry, $\xi=0.82$ and the Stage-2 laser, and uses four AlGaAs mirrors designed for oblique incidence. The mirrors are optically contacted to a monolithic Si spacer ($\approx50\times10\times10$\,cm$^3$) operated at the 124\,K zero-expansion point of silicon (\textcolor{linkcol}{Sec.~S-C}).

The gain in reach is modest. Four reflections give $\ell=25$\,ppm with the mirrors demonstrated in 2026 and 15\,ppm with the best reported coatings~\cite{Cole2016}. The reach is then $1.2\times10^{-13}$ and $7.2\times10^{-14}$\,GeV$^{-1}$ (\tabref{tab:params}). The finesse record of two-mirror crystalline cavities does not carry over to a four-mirror ring, and the angle of incidence cannot be reduced, because $\xi=\tan^2\theta_i$ (\secref{sec:theory}). The case for Stage~3 rests on two other properties. First, a non-planar ring rotates the polarization at first order, by $\approx40$\,rad per metre of out-of-plane displacement of any one mirror (\secref{sec:technical}). The monolithic, vibration-insensitive spacer is what makes the resulting allowance of $\sim4\times10^{-17}$\,m\,Hz$^{-1/2}$ credible. Second, silicon at 124\,K, with high thermal conductivity and zero expansion, can hold 0.4--0.7\,MW with suppressed thermoelastic lensing. The absorbed power, 1.6--2.7\,W, is within the lift of a 124\,K pulse-tube system~\cite{Ma2024} but beyond that of 4\,K coolers.

The crystalline coatings also bring four issues, quantified in \textcolor{linkcol}{Sec.~S-C}:
\begin{itemize}
\item a static retardance of $\approx1.1$\,mrad per mirror. It is absorbed into the co-resonance budget by the orientation of the crystal axes (\textcolor{linkcol}{Eq.~(S16)});
\item a photo-induced birefringence that has not been measured at MW\,cm$^{-2}$~\cite{Kedar2023,Ma2024};
\item two-photon absorption in GaAs at 1542\,nm~\cite{Hurlbut2007}, which we estimate to be negligible ($0.14$\,ppm per reflection; \textcolor{linkcol}{Eq.~(S17)});
\item the lower p-polarized reflectivity of a quarter-wave stack at $42^\circ$ ($T_p/T_s\simeq7$). Equal s and p finesse requires about 56 layer pairs and a polarization-balanced coupler (\textcolor{linkcol}{Sec.~S-C}).
\end{itemize}
Stage~3 is therefore organized around five milestones with go/no-go criteria, the first being a four-mirror loss of $\le15$\,ppm at oblique incidence. If that is not met, the resources go into a longer room-temperature monolithic ring instead.

%=====================================================================
\section{Technical-noise requirements}
\label{sec:technical}
%=====================================================================
Stage~1 requires a total classical rotation noise below $2.7\times10^{-10}$\,rad\,Hz$^{-1/2}$ from $\sim1$\,Hz to $f_{\rm pole}$. That is $\sim1\times10^4$ times below the DANCE Act-1 level at 5\,Hz. Expressed as an equivalent rotation per round trip, the allowances are $\sqrt{S_\rho}\simeq9\times10^{-14}$\,rad\,Hz$^{-1/2}$ for Stage~1 and $1.3$--$2\times10^{-15}$\,rad\,Hz$^{-1/2}$ for Stages~2 and 3 (\tabref{tab:params}, \textcolor{linkcol}{Eq.~(S18)}). \tabref{tab:noise} lists the dominant couplings and the mitigation we plan for each; quantitative Stage-2 allowances are given in \textcolor{tabcol}{Table~S5}.

\paragraph*{Geometric rotation from non-planarity.}
A ring whose beam path is not planar rotates the polarization geometrically, as in non-planar ring oscillators~\cite{Kane1985}. The rotation is reciprocal and indistinguishable from the axion effect except through its spectrum. A three-dimensional polarization trace through our bow-tie shows that raising any one mirror out of plane by $h$ produces a round-trip rotation $\rho\simeq\kappa_{\rm np}h$ with $\kappa_{\rm np}\approx1.8/l_2\approx40$\,rad\,m$^{-1}$, linear in $h$ (\textcolor{linkcol}{Eq.~(S19)}). The differential out-of-plane mirror motion must therefore stay below $\sim2\times10^{-15}$\,m\,Hz$^{-1/2}$ in Stage~1 and $3$--$5\times10^{-17}$\,m\,Hz$^{-1/2}$ in Stages~2 and 3 [\textcolor{linkcol}{Eqs.~(S20) and (S21)}]. This is the most demanding requirement of the design, and it motivates a monolithic spacer from Stage~2 on. For scale, the DANCE Act-1 floor corresponds to $\sim10^{-10}$\,m\,Hz$^{-1/2}$ of out-of-plane motion with this coefficient, typical of mirror mounts on an optical table. Non-planarity is therefore a plausible, though unverified, contributor to that floor.

\begin{table}[t]
\caption{\label{tab:noise}Classical noise couplings and mitigations. Quantitative allocations are to be fixed by the measured transfer functions.}
\begin{ruledtabular}
\begin{tabular}{p{2.3cm}p{5.6cm}}
Source & Coupling and mitigation\\
\hline
Laser RIN & Couples through any static rotation offset. Suppressed by ratiometric (s/p) normalization and intensity stabilization.\\
Coating birefringent noise & Retardance fluctuations of crystalline coatings (Stage~3) couple through crystal-axis misalignment. Requires sub-mrad axis alignment.\\
Frequency noise & Converts to p amplitude through residual $\Delta_p$. Suppressed by PDH lock and by enforcing \eqnref{eq:coresreq}.\\
Mirror birefringence drift & Thermal and coating fluctuations of $\Delta\phi_{sp}$. Mitigated by temperature control and by real-time $\dnu$ monitoring (\secref{sec:coresonance}).\\
Vibration, non-planarity & First-order geometric rotation, $\approx40$\,rad per metre of out-of-plane mirror motion (cavity resonances near 40\,Hz in DANCE). Mitigated by a monolithic spacer (Si at 124\,K in Stage~3) and isolation.\\
Common-mode rejection & Counter-propagating double pass with differential readout~\cite{Obata2018}.\\
Squeezing phase jitter & $S_{\rm sqz}\to e^{-2r}\cos^2\theta_{\rm rms}+e^{2r}\sin^2\theta_{\rm rms}$. Requires $\theta_{\rm rms}\lesssim10$\,mrad for 10\,dB.\\
Backscatter & Parasitic interference at audio frequencies. Mitigated by angled, low-scatter optics and Faraday isolation.\\
\end{tabular}
\end{ruledtabular}
\end{table}
%TODO: add measured or estimated coupling coefficients for each line once the Stage-1 cavity is characterized.

%=====================================================================
\section{Data analysis}
\label{sec:analysis}
%=====================================================================
The homodyne record is calibrated to $\delta\theta_{\rm out}(t)$ using the comb-measured round-trip phase $\Delta\phi_{sp}$ (hence $\Delta_p$) and \eqnref{eq:transfer}. We then search the power spectrum for excess power in bands of width $\sim m_a v^2$. The analysis follows the frequentist procedure of Refs.~\cite{Nakatsuka2022,Oshima2023}: the axion amplitude is Rayleigh distributed, as appropriate for a virialized Gaussian field~\cite{Bao2026}; the background is estimated from a running median; and candidates are subjected to persistence and linewidth vetoes. A monitoring channel at the analysis frequencies, consisting of the PDH error signal and the $\dnu$ record, vetoes lines of instrumental origin. Such lines limited the DANCE Act-1 candidate list~\cite{Oshima2023}.

A candidate can also be tested against the motion of Earth through the Galactic DM wind~\cite{Krauss2026}. Because $\lambda_a\gg L$, the ring responds to the spatially uniform part of the field (\figref{fig:fig2}). Its signal amplitude therefore carries no sidereal modulation at leading order, unlike the differential response of a Michelson interferometer, which retains only the field gradient~\cite{Krauss2026}. Earth's orbital motion changes the wind speed by about 14\% peak to trough. This modulates the width of the axion line and shifts its center by $\Delta f_a/f_a\sim10^{-7}$, with a one-year period and a known phase~\cite{Krauss2026}. Both effects are small compared with the $10^{-6}$ linewidth and can be resolved only for a strong candidate. They are, however, decoupled from terrestrial systematics, as is a correlation of the candidate frequency between independent detectors.

%=====================================================================
\section{Discussion}
\label{sec:discussion}
%=====================================================================
\paragraph*{Relation to previous work.}
The ingredients of this proposal build on earlier work, and we state explicitly how they differ.
\begin{enumerate}
\item[(i)] Simultaneous s--p resonance by wavelength tuning has been demonstrated with zero-phase-shift mirrors~\cite{Kume2025}. There the reflective phase difference was calibrated offline, and its stability was recorded over 24\,h with an auxiliary beat note, which revealed drifts attributed to room-temperature changes of the coatings. The protocol of \secref{sec:coresonance} differs in that $\dnu$ is referenced to an optical frequency comb, measured continuously during science data, and actively servoed. Coating-phase drift is thereby converted from a systematic into a monitored and corrected quantity.
\item[(ii)] Squeezed-light enhancement of cavity polarimetry was proposed in Ref.~\cite{Martynov2020}. Here we add three elements. First, injected squeezing reaches the readout port only within the p-mode linewidth, so it imposes the same co-resonance condition, \eqnref{eq:coresreq}, as the signal itself. Second, phase-sensitive amplification of the p port before detection makes the quantum enhancement robust against readout losses. Third, we show that intrinsic mirror loss bounds the on-resonance sensitivity independently of the injected squeezing. In the loss-dominated regime of high-finesse stages the role of squeezing is bandwidth, as in microwave haloscopes~\cite{Malnou2019}, and a reflection readout is optimal (\textcolor{linkcol}{Sec.~S-B}).
\item[(iii)] The sensitivity projections (\tabref{tab:params}, \figref{fig:fig3}) follow established practice~\cite{Obata2018,Oshima2023}, and the mass range they cover is complementary to existing searches (\figref{fig:fig4}). Their purpose here is to quantify the classical-noise requirement, $\sim10^4$ below the DANCE Act-1 level, that any quantum enhancement presupposes.
\end{enumerate}

\paragraph*{Complementarity with photon counting.}
The linear readout of \secref{sec:readout} is required for $m_a\lesssim10^{-11}$\,eV, where the signal sidebands lie within Hz--kHz of the carrier. At $m_a\gtrsim10^{-10}$\,eV the carrier can be removed by optical filtering, and single-photon counting with low dark rates outperforms squeezed heterodyne readout~\cite{Yu2024}. This would extend the apparatus toward the optical windows of LIDA and ADBC (\figref{fig:fig4}). Because the cavity, the co-resonance servo and the p-port optics are common to both schemes, a single apparatus could cover the low-mass range with homodyne readout and the high-mass range with photon counting. %TODO (author): decide whether to quantify the high-mass photon-counting branch in this paper or defer it.

\paragraph*{Outlook.}
Three extensions follow from this work. The first is experimental: a demonstration of comb-referenced, continuously servoed co-resonance with $|\dnu|\lesssim1$\,kHz at $\Fin\sim10^4$, followed by squeezed-vacuum injection through the co-resonant cavity, would validate the two elements on which Stage~1 rests. For Stage~3 the critical measurements are the four-mirror loss of oblique-incidence AlGaAs mirrors and their photo-induced birefringence at MW\,cm$^{-2}$ (milestones M1--M2 of \textcolor{linkcol}{Sec.~S-C}). The second is theoretical. A residual detuning $\Delta_p\neq0$ rotates the readout quadrature by a frequency-dependent angle [\eqnref{eq:transfer}]. Injected squeezing with a fixed squeezing angle is then degraded across the analysis band, as for detuned configurations in gravitational-wave detectors, which use frequency-dependent squeezing. Deriving this degradation as a function of $\dnu$ would turn the co-resonance servo of \secref{sec:coresonance} into an explicit quantum-noise requirement. We will address it in future work.

The third concerns the readout beyond the quantum limit of linear detection. In Stages~2 and 3 the on-resonance reach is already set by intrinsic loss for any injected squeezing (\textcolor{linkcol}{Sec.~S-B}), and for $m_a\lesssim10^{-14}$\,eV, where $\tau_c$ is comparable to or longer than $T$, the signal is effectively a deterministic tone for which homodyne detection is near optimal. For heavier axions, however, the field is stochastic over $M=T/\tau_c\gg1$ independent coherence intervals, and the optimal measurement of a random waveform in a lossy sensor is non-Gaussian: photon counting at a dark port, combined with squeezing where available~\cite{McCuller2022,ShiZhuang2023,Gardner2025}. Vacuum produces no counts, so the threshold signal per coherence interval falls from $\sim M^{-1/2}$ for homodyne to $\sim M^{-1}$ for background-free counting, a gain of $\sim M^{1/4}$ in $\gag$: about 3, 9 and 30 at $m_a=10^{-14}$, $10^{-12}$ and $10^{-10}$\,eV for $T=1$\,yr. With the $\sim6\times10^{-6}$\,s$^{-1}$ dark-count rate of superconducting nanowire detectors at 1.5\,$\mu$m~\cite{Chiles2022}, the gain is reduced to $\sim2.5$ at $10^{-12}$\,eV and $\sim8$ at $10^{-10}$\,eV, and vanishes below $\sim10^{-13}$\,eV. The ring is well suited to this readout because the signal leaves in the orthogonal polarization, so the p port is a dark port by construction. The open problem is carrier rejection: $\sim10^{20}$ carrier photons per second must be suppressed below the dark-count rate, $\sim250$\,dB, comparable to the contrast required by photon-counting interferometers~\cite{McCuller2022}. Polarization extinction provides $\sim100$\,dB; the remainder requires spectral filtering only $f_a$ (Hz--kHz) from the carrier, because the static p leakage at $\omega_0$ is itself co-resonant. Counting also gives up the spectral resolution of homodyne detection, so the classical rotation-noise allowances of \secref{sec:technical} would apply integrated over the detection band. Quantum-nondemolition photon counting, demonstrated with superconducting qubits 15.7\,dB below the quantum limit~\cite{Dixit2021}, and narrowband atomic or rare-earth-ion filters and memories are natural candidates for an optical implementation; several rings sharing distributed squeezing~\cite{Brady2022} would add spatial-correlation vetoes. We regard this as an upgrade path for the upper part of the mass range, not as part of the staged baseline.

%=====================================================================
\section{Conclusion}
%=====================================================================
We have proposed a field-free, ring-cavity search for ultralight axion dark matter (\figref{fig:fig1}) covering $10^{-17}\lesssim m_a\lesssim10^{-10}$\,eV, a range largely unexplored by laboratory searches (\figref{fig:fig4}). Its three new elements are a comb-referenced servo that enforces s--p co-resonance, a linear homodyne readout with squeezed-vacuum injection, and phase-sensitive amplification before detection loss. These address the two problems that limited the first bow-tie-cavity search. If classical polarization noise can be brought to the shot-noise level, a 1\,m, finesse-$10^4$, 1\,W cavity reaches $\gag\sim4.9\times10^{-12}$\,GeV$^{-1}$ for $m_a\lesssim10^{-16}$\,eV, and $2.5\times10^{-12}$\,GeV$^{-1}$ with 6\,dB of squeezing. A 10\,W cavity whose finesse is set by 20\,ppm of intrinsic loss reaches $\sim9.5\times10^{-14}$\,GeV$^{-1}$ with a reflection readout. A cryogenic monolithic silicon ring with crystalline mirrors reaches $\sim7\times10^{-14}$\,GeV$^{-1}$ if its four-mirror loss is $\le15$\,ppm, and supplies the mechanical rigidity that the non-planarity allowance demands. All lie well below the CAST limit, and Stages~2 and 3 also below the astrophysical bound from NGC~1275 for $m_a\lesssim10^{-13}$\,eV.

\begin{acknowledgments}
The authors thank Byeong Rok Ko for his careful reading of the manuscript and his valuable comments. T.H.Y. was supported by the National Research Foundation of Korea (NRF) under Grant No.~RS-2022-NR068815, and in part by NRF Grant No.~RS-2023-NR068116 and by IBS-R023-D1. E.W was supported by NRF Grant No.~RS-2022-NR068913.
\end{acknowledgments}

%% BibTeX bibliography: every entry in axion.bib carries a checked DOI
\bibliography{axion}

\end{document}

\title{Supplementary Material for\\ ``Comb-referenced co-resonant ring-cavity polarimetry with squeezed-light readout for ultralight axion dark matter''}

\author{Tai Hyun Yoon}
\email{thyoon@korea.ac.kr}
\affiliation{Department of Physics and School of Quantum, Korea University, Seoul 02841, Republic of Korea}
\affiliation{Center for Molecular Spectroscopy and Dynamics, Institute for Basic Science (IBS), Seoul 02841, Republic of Korea}

\author{Eunil Won}
\email{eunilwon@korea.ac.kr}
\affiliation{Department of Physics, Korea University, Seoul 02841, Republic of Korea}

\date{\today}

\maketitle

\noindent Equations, figures, tables and sections without the prefix S refer to the main text.

This Supplementary Material provides derivations and technical details that support the main text. \secref{sec:A} develops the axion electrodynamics, derives the response and geometric factor of the ring cavity, and derives the coupled-mode equations of the main text from the Heisenberg equations of motion. \secref{sec:B} develops the quantum input--output description of the optical readout, including intrinsic cavity loss, squeezed-vacuum injection, reflection and transmission readout, and bichromatic local-oscillator detection. \secref{sec:C} describes the proposed cryogenic monolithic silicon ring with crystalline AlGaAs mirrors and its optical, thermal and birefringence requirements. \secref{sec:D} derives the technical-noise requirements and describes the comb-referenced co-resonance control, including coating dispersion and the required tuning range. \secref{sec:E} gives the sideband bookkeeping for the bichromatic local oscillator.
%=====================================================================
\section{Axion electrodynamics and the ring-cavity response}
\label{sec:A}
%=====================================================================
\subsection{Axion field and circular birefringence}
The local axion field is a Gaussian random superposition of many virialized plane-wave modes with random phases~\cite{Foster2018,Centers2021,Nakatsuka2022}. Over a coherence time $\tau_c$ [\textcolor{linkcol}{Eq.~(2)}], it may be approximated by the quasimonochromatic field of \textcolor{linkcol}{Eq.~(1)}, with an approximately constant phase and a Rayleigh-distributed amplitude normalized by the local dark-matter density, as described in the main text. Its occupation number per de Broglie volume is enormous for $m_a\ll1$\,eV, which justifies its treatment as a classical background field. A quantum treatment of the axion gives the same response at leading order in $\gag$~\cite{Bao2026}. The quantum description required here is therefore that of the optical field (\secref{sec:B}).

The interaction~\cite{Sikivie1983,Wilczek1987}
\begin{equation}
\mathcal L_{a\gamma}
=-\frac14 g_{a\gamma\gamma}aF_{\mu\nu}\tilde F^{\mu\nu}
=g_{a\gamma\gamma}a \mathbf E \cdot \mathbf B
\nonumber
\end{equation}
modifies Maxwell's equations. For virialized axion dark matter, spatial gradients are suppressed relative to the time derivative by the virial velocity, $|\nabla a|/|\dot a|\sim v\sim10^{-3}$, and the cavity is much smaller than the axion de Broglie wavelength. Neglecting these gradients to leading order gives
\begin{equation}
\nabla\times\mathbf B-\partial_t\mathbf E=
\gag\bigl(\dot a\,\mathbf B+\nabla a\times\mathbf E\bigr)
\simeq\gag\,\dot a\,\mathbf B,
\qquad
\nabla\cdot\mathbf E=-\gag\,\nabla a\cdot\mathbf B\simeq0.
\label{eq:maxwell}
\end{equation}
In the adiabatic limit, $m_a\ll\omega_0$, a helicity eigenstate in temporal gauge obeys $\nabla\times\mathbf{A}_\pm=\pm k\mathbf{A}_\pm$. Equation~(\ref{eq:maxwell}) then gives the split dispersion of \textcolor{linkcol}{Eq.~(3)}, and hence the rotation rate \textcolor{linkcol}{Eq.~(5)} and the path integral \textcolor{linkcol}{Eq.~(6)}~\cite{Carroll1990,Harari1992,Obata2018}. The ring cavity measures directly the spatially uniform part of the field. A differential measurement between two arms, as in a Michelson interferometer, cancels this part and retains only the gradient term, suppressed by $L/\lambda_a$~\cite{Krauss2026}.

\subsection{Helicity flip and the geometric factor of an arbitrary ring}
An ideal mirror reverses the helicity at every reflection, whatever the angle of incidence (\textcolor{linkcol}{Sec.~II}). Consider a closed ring of $N$ arms (with $N$ even) of lengths $\ell_k$, and let $t_k$ be the time at which the light leaves mirror $k$. The rotation accumulated in one round trip is
\begin{equation}
\delta\theta_{\rm rt}(t)=\frac{\gag}{2}\sum_{k=1}^{N}(-1)^k\bigl[a(t_{k+1})-a(t_k)\bigr].
\label{eq:thetart}
\end{equation}
In the Fourier domain, $\delta\tilde\theta_{\rm rt}(\Omega)=(\gag/2)\,\tilde a(\Omega)\,S(\Omega)$ with $S(\Omega)=\sum_k(-1)^k\bigl(e^{i\Omega t_{k+1}}-e^{i\Omega t_k}\bigr)$. For $\Omega L\ll1$, $S\simeq i\Omega\sum_k(-1)^k\ell_k$, so
\begin{equation}
\delta\tilde\theta_{\rm rt}(\Omega)\simeq\xi\,\frac{\gag}{2}\,(i\Omega)\,\tilde a(\Omega)\,L,\qquad
\xi=\frac{\bigl|\sum_k(-1)^k\ell_k\bigr|}{\sum_k\ell_k}.
\label{eq:xigen}
\end{equation}
For $m_a\le10^{-10}$\,eV and $L=1$\,m, the upper edge of the mass range of this work (\textcolor{figcol}{Fig.~4}), $\Omega L\le5\times10^{-4}$, and the corrections to Eq.~(\ref{eq:xigen}) are below $10^{-7}$. The frequency dependence of the response therefore comes entirely from the cavity pole.

For the bow-tie (arms $l_2,l_1,l_2,l_1$), Eq.~(\ref{eq:xigen}) reproduces \textcolor{linkcol}{Eq.~(8)}. For a linear cavity it gives $\xi=0$. The next order in $\Omega L$ leaves a residual of relative order $(\Omega L)^2\sim(f_a/f_{\rm FSR})^2$, the broadband suppression found for Fabry--P\'erot arm cavities, which recover a sharp response only at $f_a=f_{\rm FSR}$~\cite{Nagano2019,Krauss2026}. If the four mirrors sit at the corners of a rectangle with short sides $l_2$ and diagonals $l_1$, every angle of incidence equals $i=45^\circ-\alpha/2$ with $\sin\alpha=l_2/l_1=\cos2i$, and
\begin{equation}
\xi=\frac{1-\cos2i}{1+\cos2i}=\tan^2 i .
\label{eq:tan2}
\end{equation}

\begin{table}[b]
\caption{\label{tab:xi}Geometric factor of a rectangular bow-tie, Eq.~(\ref{eq:tan2}), with $l_2/l_1=\cos2i$. ``Penalty'' is the factor by which $\gag^{\min}$ worsens relative to the main-text geometry ($i=42.2^\circ$, $\xi=0.82$).}
\begin{ruledtabular}
\begin{tabular}{lcccccc}
$i$ & $45^\circ$ & $42.2^\circ$ & $30^\circ$ & $20^\circ$ & $10^\circ$ & $5^\circ$\\
\hline
$l_2/l_1$ & 0 & 0.099 & 0.50 & 0.77 & 0.94 & 0.985\\
$\xi$ & 1 & 0.82 & 0.33 & 0.13 & 0.031 & 0.0077\\
Penalty & 0.82 & 1 & 2.5 & 6.2 & 26 & 107\\
\end{tabular}
\end{ruledtabular}
\end{table}

\tabref{tab:xi} lists values. At near-normal incidence consecutive arms are almost antiparallel, and closure of the path forces their lengths to balance. The signal is then suppressed as $\xi\simeq i^2$. This excludes near-normal and folded multipass rings, even though they would remove the s--p reflection-phase difference. In particular, a zigzag between flat mirrors closed by two curved end mirrors at normal incidence retraces itself and has $\xi=0$ exactly. Folding does not lengthen the storage time either: with per-bounce loss $\ell_b$ and mean distance $d$ between bounces, $\tau\simeq d/(c\,\ell_b)$, independent of the number of bounces. The angle of incidence must therefore stay near $40$--$45^\circ$, and the s--p splitting it produces must be nulled actively (\textcolor{linkcol}{Sec.~III}).

\subsection{Derivation of the coupled-mode equations}
\label{sec:cmderiv}
We derive \textcolor{linkcol}{Eq.~(12)} and \textcolor{linkcol}{Eq.~(13)} from the Heisenberg equations of motion of the two cavity modes. We keep $\hbar$ explicit and set $c=1$.

\paragraph*{Interaction Hamiltonian.} The cavity is much smaller than the axion de Broglie wavelength, so $a=a(t)$ is uniform over the light path (\secref{sec:A}). In temporal gauge, $\mathbf E=-\dot{\mathbf A}$ and $\mathbf B=\nabla\times\mathbf A$. Using $d(\mathbf A\cdot\mathbf B)/dt=2\dot{\mathbf A}\cdot\mathbf B-\nabla\cdot(\mathbf A\times\dot{\mathbf A})$, the interaction Lagrangian density becomes
\begin{equation}
\gag a\,\mathbf E\cdot\mathbf B
=\frac{\gag}{2}\,\dot a\,\mathbf A\cdot(\nabla\times\mathbf A)
-\frac{\gag}{2}\frac{d}{dt}\bigl(a\,\mathbf A\cdot\mathbf B\bigr)
-\frac{\gag}{2}\,a\,\nabla\cdot(\mathbf A\times\dot{\mathbf A}).
\label{eq:Lint}
\end{equation}
The total time derivative does not change the equations of motion. The divergence integrates to a surface term that vanishes on ideal mirrors, where the tangential components of $\mathbf A$ vanish. The remaining term contains no $\dot{\mathbf A}$, so the canonical momenta are unchanged and
\begin{equation}
H_{\rm int}=-\frac{\gag}{2}\,\dot a(t)\int\mathbf A\cdot(\nabla\times\mathbf A)\,d^3r .
\label{eq:Hint}
\end{equation}
The axion couples to the optical helicity $\int\mathbf A\cdot(\nabla\times\mathbf A)\,d^3r$~\cite{Carroll1990,Harari1992}; Eq.~(\ref{eq:maxwell}) and \textcolor{linkcol}{Eq.~(3)} follow from the same term.

\paragraph*{Mode expansion.} Near the laser frequency we keep one longitudinal order and its two polarization modes, s and p, with annihilation operators $A_s$ and $A_p$ normalized so that $A_\sigma^\dagger A_\sigma$ is the photon number. On leg $j$, of length $\ell_j$ and direction $\hat{\bm k}_j$, the vector potential is
\begin{equation}
\mathbf A(\mathbf r,t)=\sum_{\sigma=s,p}\sqrt{\frac{\hbar}{2\omega_\sigma}}\Bigl[A_\sigma\,\hat{\bm e}_{\sigma,j}\,u(\mathbf r)\,e^{i\bm k_j\cdot\mathbf r}+{\rm h.c.}\Bigr],
\qquad\int_{\rm ring}|u|^2d^3r=1,
\label{eq:modeexp}
\end{equation}
so that leg $j$ carries the fraction $\ell_j/L$ of the mode volume. In the local helicity basis $\hat{\bm e}_{\pm,j}=(\hat{\bm e}_s\pm i\,\hat{\bm e}_{p,j})/\sqrt2$, with components $A_\pm=(A_s\mp iA_p)/\sqrt2$ as in \textcolor{linkcol}{Eq.~(11)}, a transverse plane wave obeys $\nabla\times(\hat{\bm e}_{\pm,j}e^{i\bm k_j\cdot\mathbf r})=\pm k\,\hat{\bm e}_{\pm,j}e^{i\bm k_j\cdot\mathbf r}$. Inserting Eq.~(\ref{eq:modeexp}) into the helicity integral, dropping the terms $A_\sigma A_{\sigma'}$ and $A_\sigma^\dagger A_{\sigma'}^\dagger$ that oscillate at $2\omega$ (rotating-wave approximation), normal ordering, and using $k=\omega$, gives for leg $j$
\begin{equation}
\int_{{\rm leg}\,j}\mathbf A\cdot(\nabla\times\mathbf A)\,d^3r=\hbar\,\frac{\ell_j}{L}\,\bigl(A_+^\dagger A_+-A_-^\dagger A_-\bigr)_j .
\label{eq:helleg}
\end{equation}
An ideal mirror reverses the helicity (\secref{sec:A}, \textcolor{linkcol}{Sec.~II}). Relative to a reference leg, the helicity number of leg $j$ is therefore $(-1)^{n_j}N_h$, where $N_h\equiv A_+^\dagger A_+-A_-^\dagger A_-$ refers to the reference leg and $n_j$ is the number of reflections between leg $j$ and the end of the round trip. Summing over the legs,
\begin{equation}
H_{\rm int}=-\hbar\,\frac{\gag}{2}\,\dot a(t)\,\Bigl[\sum_j(-1)^{n_j}\frac{\ell_j}{L}\Bigr]N_h .
\label{eq:Hint2}
\end{equation}
The bracket has magnitude $\xi$ [Eq.~(\ref{eq:xigen})]. Its sign depends on the choice of reference leg and, like the overall sign of \textcolor{linkcol}{Eq.~(5)}, on the conventions for helicity and for the sign of $\gag$; it does not affect the measured amplitude. We choose it so that the rotation is $R(\theta)$ of \textcolor{linkcol}{Eq.~(11)} with $\dot\theta>0$ for $\gag\dot a>0$. In the s/p basis $N_h=i\,(A_p^\dagger A_s-A_s^\dagger A_p)$, and
\begin{equation}
H_{\rm int}=i\hbar\,G(t)\,\bigl(A_p^\dagger A_s-A_s^\dagger A_p\bigr),\qquad G(t)=\xi\,\frac{\gag}{2}\,\dot a(t).
\label{eq:Hbs}
\end{equation}
This is a time-dependent beam-splitter (SO(2)) coupling between the s and p modes. It conserves the total photon number $A_s^\dagger A_s+A_p^\dagger A_p$.

\paragraph*{Heisenberg--Langevin equations.} The system Hamiltonian is $H=\hbar\omega_sA_s^\dagger A_s+\hbar\omega_pA_p^\dagger A_p+H_{\rm int}$. Each mode also couples to the external continua at the input coupler ($j=1$), the output coupler ($j=2$) and the loss channel ($j={\rm loss}$). Eliminating these continua in the Markov approximation~\cite{Gardiner1985} gives
\begin{equation}
\dot A_\sigma=-\frac{i}{\hbar}\bigl[A_\sigma,H\bigr]-\frac{\kappa_\sigma}{2}A_\sigma+\sum_j\sqrt{\kappa_{j,\sigma}}\,A_{\sigma,j}^{\rm in}(t),\qquad\sigma=s,p,
\label{eq:HL}
\end{equation}
with $\kappa_\sigma=\sum_j\kappa_{j,\sigma}$. We move to the frame rotating at the laser frequency $\omega_L=\omega_s$, to which the laser is locked, by $A_\sigma\to A_\sigma e^{-i\omega_Lt}$. Because $H_{\rm int}$ conserves photon number, it is unchanged. The free terms leave $-i(\omega_p-\omega_s)A_p=+i\Delta_pA_p$, with $\Delta_p=\omega_s-\omega_p=2\pi\dnu$, and nothing for $A_s$. The commutators
\begin{equation}
\bigl[A_s,\,A_p^\dagger A_s-A_s^\dagger A_p\bigr]=-A_p,\qquad
\bigl[A_p,\,A_p^\dagger A_s-A_s^\dagger A_p\bigr]=A_s
\end{equation}
give $-(i/\hbar)[A_s,H_{\rm int}]=-G\,A_p$ and $-(i/\hbar)[A_p,H_{\rm int}]=+G\,A_s$. Inserting these in Eq.~(\ref{eq:HL}), with the carrier injected only at port 1 in s, reproduces \textcolor{linkcol}{Eq.~(12)} and \textcolor{linkcol}{Eq.~(13)}.

\paragraph*{Consistency with the round-trip picture.} Without damping and with $\Delta_p=0$, the Jones vector $J=(A_s,A_p)^{\rm T}$ obeys $\dot J=-iG\sigma_yJ$, so $J(t)=R(\theta)J(0)$ with $\dot\theta=G$. Over one round trip $T_{\rm rt}=L$ the rotation is $GT_{\rm rt}=\xi(\gag/2)\dot a\,L=\delta\theta_{\rm rt}$, in agreement with Eq.~(\ref{eq:xigen}). Equivalently, Eq.~(\ref{eq:Hbs}) shifts the two helicity modes by $\mp G$, the round-trip average of the split dispersion of \textcolor{linkcol}{Eq.~(3)}.

\paragraph*{Approximations.} (i)~$m_aL\ll1$, so $\dot a$ is constant over a round trip; otherwise $GT_{\rm rt}$ is replaced by $(\gag/2)\tilde a(\Omega)S(\Omega)$ of \secref{sec:A}, with corrections below $10^{-7}$ here. (ii)~$\kappa_\sigma T_{\rm rt}\ll1$ and $|\delta\theta_{\rm rt}|\ll1$, so the round-trip map can be replaced by a rate. (iii)~$G\ll\omega$ (rotating-wave approximation). (iv)~Spatial gradients of $a$ are neglected [Eq.~(\ref{eq:maxwell})]. (v)~The curl eigenvalue $\pm k$ holds up to paraxial corrections of order $(kw)^{-2}\sim10^{-7}$. Interference terms between incident and reflected beams near each mirror oscillate on the scale of $\lambda$ and average out. (vi)~The mirrors are ideal, apart from the s--p phase difference, which is carried by $\Delta_p$.

Every rotation-like perturbation of the round trip enters in the same way as $H_{\rm int}$, including the geometric rotation of \secref{sec:nonplanar}. This is why we express all technical-noise allowances as rotations per round trip (\secref{sec:D}).

%=====================================================================
\section{Quantum-noise-limited readout with intrinsic loss}
\label{sec:B}
%=====================================================================
\subsection{Input--output relations}
We use the port decomposition of \textcolor{linkcol}{Eq.~(13)}: $\kappa_p=\kappa_1+\kappa_2+\kappa_{\rm loss}$ for the p mode (the subscript $p$ is dropped), with $\Delta_p=0$. In units of the round trip, $T_j\equiv\kappa_jT_{\rm rt}$ is the power transmission of coupler $j$, $\ell\equiv\kappa_{\rm loss}T_{\rm rt}$ the intrinsic round-trip loss (scatter, absorption and the transmission of the high reflectors), and $\Lambda=T_1+T_2+\ell=2\pi/\Fin$. The output at port $j$ is $A_j^{\rm out}=A_j^{\rm in}-\sqrt{\kappa_j}A_p$~\cite{Gardiner1985}. We compare two configurations:
\begin{itemize}
\item[(T)] \emph{Transmission}, as in \textcolor{figcol}{Fig.~1}. Carrier and squeezed vacuum enter at port 1, and the p field is read at port 2.
\item[(R)] \emph{Reflection}, block~(iii) of \textcolor{figcol}{Fig.~1}. Carrier and squeezed vacuum enter at port 1, and the p field leaving port 1 is separated by a polarizing beam splitter and read out. Port 2 is a high reflector ($T_2\to0$, included in $\ell$).
\end{itemize}
With injected squeezed variance $V_0$ in the signal quadrature (vacuum $=1$), the readout noise is
\begin{align}
N_{\rm T}(\Omega)&=|t|^2V_0+1-|t|^2,& t&=\frac{\sqrt{\kappa_1\kappa_2}}{\kappa_p/2-i\Omega},\label{eq:NT}\\
N_{\rm R}(\Omega)&=|r|^2V_0+1-|r|^2,& r&=1-\frac{\kappa_1}{\kappa_p/2-i\Omega}.\label{eq:NR}
\end{align}
For $\Delta_p=0$, $t(\Omega)=t^*(-\Omega)$ and $r(\Omega)=r^*(-\Omega)$, so the cavity does not rotate the squeezing quadrature. The signal amplitude at the readout port is $\propto\sqrt{\kappa_{\rm read}}\,|A_s|/|\kappa_p/2-i\Omega|$ with $|A_s|^2\propto4\kappa_1/\kappa_p^2$ [\textcolor{linkcol}{Eq.~(14)}].

\subsection{Squeezing cannot beat intrinsic loss on resonance}
On resonance, the amplitude signal-to-noise ratio per $\sqrt{P_{\rm in}}$ in configuration (R) is
\begin{equation}
\sqrt{\rm SNR_R}\propto\frac{4T_1/\Lambda^2}{\sqrt{(1-2\etaesc)^2V_0+4\etaesc(1-\etaesc)}},\qquad\etaesc=\frac{T_1}{\Lambda}.
\label{eq:snrR}
\end{equation}
Maximizing over $T_1$ at fixed $\ell$ gives $\sqrt{\rm SNR_R}\propto1/\ell$ for \emph{every} $V_0$. For $V_0=1$ the optimum is critical coupling ($T_1=\ell$). For $V_0\to0$ any over-coupling reaches it, because the gain from squeezing exactly compensates the loss of buildup and finesse. We verified this numerically to $10^{-7}$ for $V_0=1$, 0.1, 0.01 and 0. The irreducible noise on resonance is the vacuum entering through intrinsic loss, which reaches the detector with the same cavity response as the signal. Configuration (T) loses additionally the signal leaving through port 1 and admits vacuum through port 2. Its optimum is $0.50/\ell$ without squeezing (at $T_1=T_2=\ell/2$), $0.58/\ell$ with 10\,dB, and $0.60/\ell$ in the limit $V_0\to0$.

The consequences depend on whether coupler transmission or intrinsic loss sets the linewidth:
\begin{itemize}
\item \textbf{Coupler-dominated} ($T_{1,2}\gg\ell$). For Stage~1 ($\Fin=10^4$, $\Lambda=628$\,ppm) with $\ell=20$\,ppm, configuration (T) has $T_{\rm cav}=|t(0)|^2=0.94$ [\textcolor{linkcol}{Eq.~(19)}]. 10\,dB injected gives 8.1\,dB before injection and detection losses, so the 6\,dB of \textcolor{tabcol}{Table~I} is conservative. The reach changes only by $T_{\rm cav}^{-1/2}=1.03$.
\item \textbf{Loss-dominated} ($T_j\sim\ell$). At $\Fin=10^5$ with $\ell=20$\,ppm, configuration (T) has $|t(0)|^2=0.46$. 10\,dB injected gives only 2.4\,dB, and the reach is $1.7\times10^{-13}$\,GeV$^{-1}$, 3.5 times worse than a lossless idealization. Configuration (R) at critical coupling ($\Fin=1.57\times10^5$) reaches $9.5\times10^{-14}$\,GeV$^{-1}$, the optimum for this $\ell$, with or without squeezing. Stages~2 and 3 therefore use configuration (R) (\textcolor{tabcol}{Table~I}).
\end{itemize}

\subsection{What squeezing buys at high finesse: bandwidth}
\begin{figure}[t]
\includegraphics[width=\columnwidth]{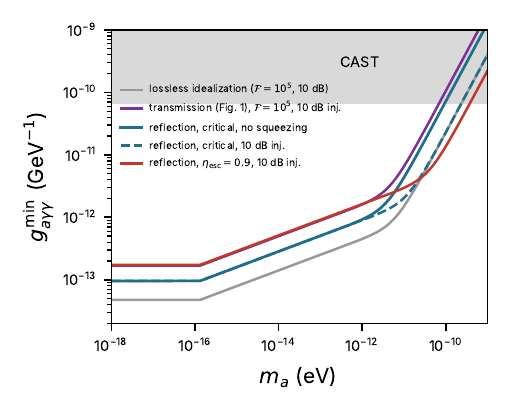}
\caption{\label{fig:sqz}One-year reach of the configurations of \tabref{tab:ports}, computed from Eqs.~(\ref{eq:NT})--(\ref{eq:NR}) with the full frequency dependence. Gray: lossless idealization. Purple: transmission readout of \textcolor{figcol}{Fig.~1} at $\Fin=10^5$ with 10\,dB injected. Blue: reflection readout at critical coupling without (solid) and with (dashed) 10\,dB injected. Red: reflection readout over-coupled to $\etaesc=0.9$ with 10\,dB injected. The shaded region is excluded by CAST~\cite{CAST2017}.}
\end{figure}

Off resonance, $|r(\Omega)|\to1$. The injected squeezing reaches the detector even in a loss-dominated cavity and extends the sensitive band above the pole. This is the optical analogue of the scan-rate gain of the HAYSTAC squeezed-state receiver~\cite{Malnou2019,Backes2021}. \Figref{fig:sqz} and \tabref{tab:ports} compare the configurations for Stage-2 parameters. At $m_a=10^{-11}$\,eV, 10\,dB injected into the critically coupled configuration (R) improves the reach from $4.3\times10^{-12}$ to $2.0\times10^{-12}$\,GeV$^{-1}$ without any cost at low mass. Squeezing thus strengthens the upper end of the mass range of \textcolor{figcol}{Fig.~4}, toward the windows of the other optical searches. Over-coupling ($\etaesc=0.9$) is better only above $\sim2\times10^{-11}$\,eV and costs a factor of 1.8 at low mass.

\begin{table}[t]
\caption{\label{tab:ports}Readout configurations for Stage-2 parameters ($L=1$\,m, $P_{\rm in}=10$\,W, $\xi=0.82$, $\eta=0.9$, $T=1$\,yr) with intrinsic loss $\ell=20$\,ppm. ``Sqz'': squeezing detected on resonance with 10\,dB injected. Reach in GeV$^{-1}$.}
\begin{ruledtabular}
\begin{tabular}{lcccc}
Configuration & $\Fin$ & Sqz & $10^{-16}$\,eV & $10^{-11}$\,eV\\
\hline
Lossless idealization & $10^5$ & 10\,dB & $4.7\times10^{-14}$ & $1.5\times10^{-12}$\\
(T), $T_1=T_2=21$\,ppm & $1.0\times10^5$ & 2.4\,dB & $1.7\times10^{-13}$ & $6.5\times10^{-12}$\\
(R), critical, no sqz & $1.57\times10^5$ & 0 & $9.5\times10^{-14}$ & $4.3\times10^{-12}$\\
(R), critical, 10\,dB & $1.57\times10^5$ & 0 & $9.5\times10^{-14}$ & $2.0\times10^{-12}$\\
(R), $\etaesc=0.9$, 10\,dB & $3.1\times10^4$ & 3.7\,dB & $1.7\times10^{-13}$ & $3.0\times10^{-12}$\\
\end{tabular}
\end{ruledtabular}
\end{table}

\subsection{Phase-sensitive amplification}
The phase-sensitive amplifier of \textcolor{figcol}{Fig.~1} makes losses \emph{after} the amplifier negligible [\textcolor{linkcol}{Sec.~IV}]. It does not act on intracavity loss, so the bound of Eq.~(\ref{eq:snrR}) is unaffected.

\subsection{Carrier homodyne versus bichromatic local oscillator}
\label{sec:blo}
The signal is a pair of p-polarized sidebands at $\omega_0\pm m_a$ within the cavity linewidth. Carrier homodyne followed by digital demodulation records every $m_a$ inside the linewidth at once, which a broadband search requires. A bichromatic local oscillator (BLO), two phase-locked tones at $\omega_0\pm\Omega_0$, also measures the quadrature formed by a correlated sideband pair, and has been used to detect broadband squeezed vacuum~\cite{Marino2007,Li2015,Embrey2016}. For the present signal:
\begin{enumerate}
\item With $\Omega_0=m_a$, both signal sidebands are mixed to DC. In the shot-noise limit this is equivalent to carrier homodyne followed by demodulation at $m_a$. It probes one mass at a time and places the signal where electronic $1/f$ noise is largest.
\item With $\Omega_0=m_a+\delta$, both signal sidebands appear at a chosen frequency $\delta$, away from $1/f$ noise. The image pair at $\omega_0\pm(m_a+2\delta)$ also reaches the detector. It lies outside the cavity linewidth and carries no signal. Relative to carrier homodyne, the signal-to-noise ratio is multiplied by $N_A/(N_A+N_B)$, where $N_A$ and $N_B$ are the noise of the signal and image pairs [\eqnref{eq:bloratio}]. This is a 3\,dB penalty when the two pairs are equally noisy. In the critically coupled configuration (R), however, the on-resonance pair is vacuum-limited ($N_A\simeq1$), while the far-detuned image pair carries the injected squeezing ($N_B\simeq V_0$). The penalty then shrinks to $10\log_{10}(1+V_0)=0.4$\,dB for 10\,dB injected. In configuration (T) the situation reverses: the image pair is reflected unsqueezed vacuum, and the penalty grows to 7\,dB when 6\,dB is detected on resonance.
\end{enumerate}
Carrier homodyne therefore remains the baseline for the broadband search. In Stages~2 and 3 an offset BLO is a nearly lossless tool for the follow-up of a candidate at known $m_a$, because it moves the detection away from electronic $1/f$ noise. It does not reduce noise of optical origin at $m_a$, such as the rotation noise of \secref{sec:D}.

%=====================================================================
\section{Stage 3: cryogenic monolithic silicon ring with crystalline mirrors}
\label{sec:C}
%=====================================================================
\subsection{State of the art at 1542\,nm}
Single-crystal silicon spacers and mirror substrates at the 124\,K zero-expansion point were introduced by PTB and JILA~\cite{Kessler2012,Matei2017}. Systems at 4\,K followed~\cite{Zhang2017,Wiens2015}. Substrate-transferred GaAs/Al$_{0.92}$Ga$_{0.08}$As crystalline coatings~\cite{Cole2013,Cole2016} now outperform dielectric coatings in a cryogenic Si cavity~\cite{Lee2026}. The parameters relevant here are collected in \tabref{tab:soa}. From $\Fin=4.7\times10^5$ and $\approx5$\,ppm scatter plus absorption per mirror~\cite{Lee2026}, each mirror transmits $\approx1.7$\,ppm (case A). The best reported losses are $\approx3$\,ppm~\cite{Cole2016}; with 1\,ppm transmission this defines case B.

\begin{table}[t]
\caption{\label{tab:soa}Cryogenic Si reference cavities with crystalline AlGaAs coatings at 1542\,nm. ``Split'': birefringent splitting of the TEM$_{00}$ polarization eigenmodes.}
\begin{ruledtabular}
\begin{tabular}{lcccc}
Cavity & Length & $T$ & $\Fin$ & Split\\
\hline
Si6 (2026)~\cite{Lee2026} & 6\,cm & 17\,K & $4.7\times10^5$ & 890\,kHz\\
Si6 (2023)~\cite{Kedar2023} & 6\,cm & 4--16\,K & $2.9\times10^5$ & 770\,kHz\\
Si5~\cite{Ma2024} & 21\,cm & 124\,K & --- & 200\,kHz\\
\end{tabular}
\end{ruledtabular}
\end{table}

\subsection{Design}
Stage~3 keeps the bow-tie geometry ($l_1=45.5$\,cm, $l_2=4.5$\,cm, $i\simeq42^\circ$, $\xi=0.82$) and the Stage-2 laser (10\,W, 1542\,nm). The four mirrors are AlGaAs coatings on Si substrates, designed for oblique incidence and optically contacted to a monolithic single-crystal Si spacer of about $50\times10\times10$\,cm$^3$ ($\approx12$\,kg). Such a spacer is about 2.4 times longer than existing Si reference spacers, but it is well within industrial crystal sizes. Czochralski ingots for 300\,mm wafers have cylindrical bodies of 1--2\,m. The magnetically stabilized Czochralski (MCz) method already produces crystals of up to 45\,cm diameter, the size considered for cryogenic silicon test masses of future gravitational-wave detectors~\cite{Evans2021}. A $50\times10\times10$\,cm$^3$ bar cut along the axis of a 300\,mm ingot therefore needs no special growth. The higher oxygen content of (M)Cz silicon is irrelevant for the spacer, which carries no light. Only the substrate of the coupler M1 transmits light, and it can be cut from float-zone material ($\lesssim5$\,ppm\,cm$^{-1}$ at 1550\,nm~\cite{Evans2021}). The fallback, a Si baseplate with optically contacted Si mirror mounts, remains available if a monolith of the required homogeneity cannot be procured.

\paragraph*{Polarization-balanced coatings.} A quarter-wave stack at $i=42^\circ$ has a lower index contrast for p than for s, so it transmits several times more p than s. Our transfer-matrix model of GaAs/Al$_{0.92}$Ga$_{0.08}$As at 124\,K ($n=3.33/2.92$) gives $T_p/T_s\simeq7$. The assumption $\Fin_s=\Fin_p$ of \textcolor{tabcol}{Table~I} therefore requires two things. The high reflectors need about 56 layer pairs (14\,$\mu$m) to reach $T_p=1.4$\,ppm ($T_s=0.2$\,ppm), against 48.5 pairs at normal incidence~\cite{Lee2026}. The coupler M1 needs a non-quarter-wave top section that equalizes $T_s$ and $T_p$. The same holds for dielectric Ta$_2$O$_5$/SiO$_2$ stacks, for which DANCE Act-1 found $\Fin_p/\Fin_s\simeq0.07$~\cite{Oshima2023}. This requirement is added to milestone M1.

The ring is operated at 124\,K rather than at 4 or 17\,K, for three reasons. First, the absorbed power is at the watt level (\secref{sec:heat}). Second, with $\alpha_{\rm Si}(124\,{\rm K})=0$ the thermoelastic surface deformation is suppressed to first order. Third, closed-cycle 124\,K systems exist~\cite{Ma2024}. Brownian coating noise, which motivates 4\,K for clocks, moves the s and p resonances together and is removed by the carrier lock. The readout is configuration (R) of \secref{sec:B} at critical coupling, with 10\,dB injected for the band above the pole.

\subsection{Reach}
Four reflections give intrinsic round-trip loss $\ell_A=4\times5+3\times1.7=25$\,ppm and $\ell_B=4\times3+3\times1=15$\,ppm. \tabref{tab:stage3} lists the resulting parameters. Relative to a Stage~2 with $\ell=20$\,ppm, case B improves the reach by a factor of 1.3 and case A is worse by 1.25. The finesse record of crystalline coatings in two-mirror cavities does not carry over to a four-mirror ring. The case for Stage~3 is therefore not finesse but two other properties:
\begin{itemize}
\item a monolithic, vibration-insensitive spacer, which is needed to meet the out-of-plane displacement allowance of \secref{sec:nonplanar};
\item a substrate that can hold 0.4--0.7\,MW of circulating power with suppressed thermoelastic lensing.
\end{itemize}

\begin{table}[t]
\caption{\label{tab:stage3}Stage-2 and Stage-3 parameters with reflection readout at critical coupling ($P_{\rm in}=10$\,W, $\xi=0.82$, $\eta=0.9$, 10\,dB injected, $T=1$\,yr). $w$ keeps the peak intensity at 5\,MW\,cm$^{-2}$; $z_R$ is the corresponding Rayleigh range. Reach in GeV$^{-1}$.}
\begin{ruledtabular}
\begin{tabular}{lccc}
 & Stage 2 & Stage 3A & Stage 3B\\
\hline
Intrinsic loss $\ell$ & 20\,ppm & 25\,ppm & 15\,ppm\\
$\Fin$ & $1.57\times10^5$ & $1.25\times10^5$ & $2.09\times10^5$\\
$P_{\rm circ}$ & 500\,kW & 400\,kW & 670\,kW\\
$w$ / $z_R$ & 2.5\,mm / 13\,m & 2.3\,mm / 10\,m & 2.9\,mm / 17\,m\\
Cavity pole & 950\,Hz & 1.2\,kHz & 720\,Hz\\
$|\dnu|$ tolerance & 95\,Hz & 120\,Hz & 72\,Hz\\
$\gag^{\min}$, $\le10^{-16}$\,eV & $9.5\times10^{-14}$ & $1.2\times10^{-13}$ & $7.2\times10^{-14}$\\
$\gag^{\min}$, $10^{-12}$\,eV & $9.0\times10^{-13}$ & $1.1\times10^{-12}$ & $6.7\times10^{-13}$\\
$\gag^{\min}$, $10^{-11}$\,eV & $2.0\times10^{-12}$ & $2.4\times10^{-12}$ & $1.7\times10^{-12}$\\
\end{tabular}
\end{ruledtabular}
\end{table}

\subsection{Issues specific to crystalline coatings}
\paragraph*{Static birefringence.} The 890\,kHz splitting of the 6\,cm cavity (FSR 2.5\,GHz) corresponds to a retardance $\delta_c\approx1.1$\,mrad per mirror at normal incidence~\cite{Lee2026}. With four parallel crystal axes the ring (FSR 300\,MHz) would acquire an extra splitting of $\approx210$\,kHz. Retarders aligned with the s/p axes add linearly:
\begin{equation}
\dnu=\frac{\mathrm{FSR}}{2\pi}\sum_{j=1}^{4}\bigl[\phi_{p,j}-\phi_{s,j}-\pi\pm\delta_c^{(j)}\bigr],
\label{eq:dnuSi}
\end{equation}
where the sign is set by the orientation of each crystal axis. The oblique-incidence term is $\sim13$\,mrad per mirror on average for a DANCE-like coating, from its 2.5\,MHz total splitting~\cite{Oshima2023}, an order of magnitude larger than $\delta_c$. The control hierarchy is therefore: (i) a phase-compensated oblique-incidence stack, (ii) crystal-axis orientation as a coarse trim, and (iii) the comb servo of \textcolor{linkcol}{Sec.~III} for the final $\lesssim100$\,Hz.

\paragraph*{Photo-induced birefringence.} Changes of up to $\sim1\%$ of the static birefringence have been observed. They are nonlinear in intensity, with response times from seconds (4 and 297\,K) to hours (124\,K)~\cite{Ma2024}. Power-dependent birefringent noise of crystalline coatings has also been characterized at 4.7 and 16.7\,K~\cite{Kedar2023}. Uncompensated, 1\% of 210\,kHz is $\sim2$\,kHz. In a symmetric bow-tie every mirror sees the same power, so crossed axes cancel the photo-induced term up to the mirror-to-mirror mismatch $r$; the requirement is $r\lesssim5\%$. The effect has never been measured at MW\,cm$^{-2}$.

\paragraph*{Two-photon absorption.} At 1542\,nm the photon energy exceeds half the GaAs gap ($2\hbar\omega=1.608$\,eV), so the high-index layers absorb two photons at a time~\cite{Hurlbut2007}. The Al$_{0.92}$Ga$_{0.08}$As layers do not. We scale the measured coefficient, 2.5\,cm\,GW$^{-1}$ at 1.68\,$\mu$m and 295\,K~\cite{Hurlbut2007}, with the two-band law $\beta\propto F_2(\hbar\omega/E_g)/E_g^3$, $F_2(x)=(2x-1)^{3/2}/(2x)^5$~\cite{Wherrett1984}. The gap is $E_g(T)=1.519-5.405\times10^{-4}T^2/(T+204)$\,eV~\cite{Vurgaftman2001}. This gives $\beta(1542\,{\rm nm})\simeq11$\,cm\,GW$^{-1}$ at 295\,K and 5.6\,cm\,GW$^{-1}$ at 124\,K, where $E_g=1.494$\,eV; scaling instead from 26\,cm\,GW$^{-1}$ at 1.06\,$\mu$m gives 15\,cm\,GW$^{-1}$ at 295\,K.

The loss per reflection is $\delta_{\rm TPA}=\beta I d_{\rm eff}$ with $d_{\rm eff}=\int_{\rm GaAs}[I_{\rm loc}(z)/I]^2dz$, where $I_{\rm loc}=n|E(z)|^2$ is the local standing-wave intensity. A transfer-matrix calculation of the 56-pair stack at $i=42.2^\circ$ gives, for the s-polarized carrier, a field node at the surface of the high-index-first stack. The local intensity peaks at $I_{\rm loc}/I=0.69$ in the first GaAs layer and decays into the stack, so that $d_{\rm eff}=0.049\,\mu$m (0.046\,$\mu$m at 295\,K). At $I=5$\,MW\,cm$^{-2}$ this gives
\begin{equation}
\delta_{\rm TPA}\simeq0.14\ {\rm ppm}\ (124\,{\rm K}),\qquad0.25\ {\rm ppm}\ (295\,{\rm K})
\label{eq:tpa}
\end{equation}
per reflection, well below the linear loss. Two-photon absorption, and the free carriers it generates, therefore do not constrain the design. The 5\,MW\,cm$^{-2}$ cap of \tabref{tab:stage3} is retained for the photo-induced birefringence and for consistency with the intensity at which LIDA operated~\cite{Heinze2024}.

\paragraph*{Heat load.}\label{sec:heat} With $\lesssim1$\,ppm linear absorption per mirror~\cite{Cole2016,Steinlechner2015}, the absorbed power is $4\times10^{-6}P_{\rm circ}\approx1.6$--2.7\,W before two-photon absorption. This is within the lift of a 124\,K pulse-tube system and beyond that of 4\,K cryocoolers. For a Gaussian spot on a half-space, the peak temperature rise is $\Delta T=P_{\rm abs}/(2\sqrt\pi\,\kappa_{\rm th}w)$. With $\kappa_{\rm th}\simeq600$\,W\,m$^{-1}$K$^{-1}$ (Si, 124\,K) this gives $\Delta T\simeq0.1$\,K per mirror. The same absorption on fused silica at room temperature ($\kappa_{\rm th}=1.4$\,W\,m$^{-1}$K$^{-1}$) would give $\simeq40$\,K. Silicon substrates are therefore advisable already for Stage~2 (0.4\,K at 295\,K).

\subsection{Milestones}
\begin{description}
\item[M1] Oblique-incidence AlGaAs mirrors on Si: $\ell\le15$\,ppm for four reflections; $T_p\simeq T_s$ at the coupler; measured $\phi_{p}-\phi_{s}$ and its dispersion, $\delta_c$, and the crystal axes.
\item[M2] Two-mirror test cavity at 124\,K up to 5\,MW\,cm$^{-2}$: photo-induced splitting after crossed-axis cancellation $<100$\,Hz, two-photon absorption $<2$\,ppm, and the spectrum of differential s--p noise.
\item[M3] 50\,cm Si monolith and 124\,K cryostat with $\ge5$\,W lift.
\item[M4] Co-resonance $|\dnu|<100$\,Hz held for one day at $P_{\rm circ}\ge300$\,kW.
\item[M5] Squeezed reflection readout; detected squeezing above the pole in agreement with Eq.~(\ref{eq:NR}).
\end{description}
Stage~3 does not change the mass range of \textcolor{figcol}{Fig.~4}; it lowers the coupling floor within it. If M1 yields $\ell>20$\,ppm, Stage~3 brings no reach gain over Stage~2. The resources then go into a longer room-temperature monolithic ring, since $\gag^{\min}\propto(\xi\Fin L)^{-1}$ below the pole.

%=====================================================================
\section{Technical noise and co-resonance control}
\label{sec:D}
%=====================================================================
\subsection{Allowance per round trip}
Any process that produces a p field in the signal quadrature within the analysis band is indistinguishable from the axion, except through the axion's narrow line ($Q\sim10^6$). By \secref{sec:A}, every such process can be expressed as an equivalent rotation per round trip $\rho(t)$. For a lossless two-port cavity the allowance is $\sqrt{S_\rho}=(\pi/\Fin)\sqrt{S_\theta}$ with $\sqrt{S_\theta}$ from \textcolor{linkcol}{Eq.~(20)}. With intrinsic loss we scale this by the realistic reach of \secref{sec:B}. This gives
\begin{equation}
\sqrt{S_\rho}\le
\begin{cases}
8.7\times10^{-14}\ {\rm rad\,Hz^{-1/2}} & \text{Stage 1},\\
1.7\times10^{-15}\ {\rm rad\,Hz^{-1/2}} & \text{Stage 2},\\
1.3\text{--}2.1\times10^{-15}\ {\rm rad\,Hz^{-1/2}} & \text{Stage 3}.
\end{cases}
\label{eq:req}
\end{equation}

\subsection{Geometric rotation from non-planarity}
\label{sec:nonplanar}
A ring whose beam path is not planar rotates the polarization geometrically, as exploited in non-planar ring oscillators~\cite{Kane1985}. The rotation is reciprocal and, to first order, indistinguishable from the axion effect. We traced the polarization in three dimensions through the bow-tie, with mirrors at the corners of a $45.3\times4.5$\,cm$^2$ rectangle and perfect-conductor reflections. Raising any one mirror out of plane by $h$ gives
\begin{equation}
\rho\simeq\kappa_{\rm np}h,\qquad\kappa_{\rm np}\approx\frac{1.8}{l_2}\approx40\ {\rm rad\,m^{-1}},
\label{eq:nonplanar}
\end{equation}
linear in $h$. The prefactor varies from 1.8 at $l_2/l_1=0.1$ to 1.1 at $l_2/l_1\approx0.55$. With Eq.~(\ref{eq:req}), the differential out-of-plane mirror motion in the analysis band must satisfy
\begin{align}
\sqrt{S_h}&\lesssim2\times10^{-15}\ {\rm m\,Hz^{-1/2}}\quad\text{(Stage 1)},\label{eq:hreq1}\\
\sqrt{S_h}&\lesssim3\text{--}5\times10^{-17}\ {\rm m\,Hz^{-1/2}}\quad\text{(Stages 2, 3)}.\label{eq:hreq2}
\end{align}
This is the most demanding requirement of the design. From Stage~2 on it calls for a rigid monolithic spacer with vibration-insensitive mounting, as in ultrastable reference cavities~\cite{Kessler2012}, rather than discrete mirror mounts. For scale, the DANCE Act-1 floor of $3.4\times10^{-6}$\,rad\,Hz$^{-1/2}$ at 5\,Hz ($\Fin\simeq3\times10^3$)~\cite{Oshima2023} corresponds to $\sim4\times10^{-9}$\,rad per round trip, i.e.\ $h\sim10^{-10}$\,m\,Hz$^{-1/2}$ with our coefficient. That level is typical of mirror mounts on an optical table, so non-planarity is a plausible contributor to that floor. This is a hypothesis; the DANCE geometry differs from ours. A static non-planarity $h_0$ gives a DC rotation that must be nulled, and its drift must stay within the co-resonance tolerance.

\subsection{Other couplings}
\tabref{tab:noise} lists the Stage-2 allowances for the remaining couplings and complements \textcolor{tabcol}{Table~II}. Here $\varepsilon$ is the static amplitude leakage of carrier into the p mode (polarizer extinction, mirror-axis misalignment, static non-planarity). The output-referred rotation-noise allowance is $(\Fin/\pi)\sqrt{S_\rho}=8.4\times10^{-11}$\,rad\,Hz$^{-1/2}$.
\begin{itemize}
\item \emph{Intensity noise.} The leaked field lies in the signal quadrature, and its fluctuation relative to the LO normalization is $\varepsilon\,\delta I/I$.
\item \emph{Frequency and co-resonance jitter.} These produce a p field $\simeq\varepsilon\,\delta\nu/f_{\rm pole}$ in the orthogonal quadrature and couple only through a homodyne phase error $\phi_h$.
\item \emph{Coating birefringent noise.} Retardance fluctuations $\delta(t)$ couple through the axis misalignment $\varepsilon_{\rm ax}$. This matters mainly for crystalline coatings~\cite{Kedar2023,Lee2026}.
\item \emph{Thermal and length noise.} These move s and p in common mode and enter only through $\dnu$, at second order.
\end{itemize}

\begin{table}[t]
\caption{\label{tab:noise}Stage-2 allowances in the analysis band (configuration R, $\Fin=1.57\times10^5$, $f_{\rm pole}=950$\,Hz). Assumed $\varepsilon=10^{-4}$ and $\phi_h=10^{-2}$. Indicative values, to be updated with measured spectra.}
\begin{ruledtabular}
\begin{tabular}{lll}
Coupling & Quantity & Allowance\\
\hline
Non-planarity & $\sqrt{S_h}$ & $4\times10^{-17}$\,m/$\sqrt{\rm Hz}$\\
Intensity noise & $\sqrt{S_{\rm RIN}}$ & $8\times10^{-7}/\sqrt{\rm Hz}$\\
Frequency noise & $\sqrt{S_{\delta\nu}}$ & 80\,Hz/$\sqrt{\rm Hz}$\\
Coating retardance & $\varepsilon_{\rm ax}\sqrt{S_\delta}$ & $1.7\times10^{-15}$\,rad/$\sqrt{\rm Hz}$\\
Co-resonance (DC) & $|\dnu|$ & 95\,Hz\\
\end{tabular}
\end{ruledtabular}
\end{table}

\subsection{Co-resonance loop}
The loop of \textcolor{linkcol}{Sec.~III} measures $\dnu$ against the comb and steers the laser wavelength within the coating's s--p dispersion window. The laser remains PDH-locked to the cavity throughout; the comb set point is enforced by a slow actuator on the cavity (a piezo-actuated mirror in Stage~1, the spacer temperature in Stage~2), and in Stage~3 the coating temperature acts on $\dnu$ directly (see below). Wavelength-tuned co-resonance with zero-phase-shift mirrors has been demonstrated~\cite{Kume2025}. The servo bandwidth must stay well below the lowest analysis frequency, or its actuator record must be regressed, so that it cannot inject or suppress an axion-like line. For Stage~3, Eq.~(\ref{eq:dnuSi}) adds the crystal-axis term, which is set once at assembly.

\paragraph*{Dispersion and tuning range.} In a quarter-wave stack every layer has the same phase thickness for s and p, so both reflection phases equal $\pi$ at the design wavelength $\lambda^\ast$ and $\dnu(\lambda^\ast)=0$. The splitting arises from the different s and p admittances away from $\lambda^\ast$ and from fabrication errors. Our transfer-matrix model at $i=42.2^\circ$ gives a per-mirror slope of $d(\phi_p-\phi_s)/d\lambda=3.3$\,mrad\,nm$^{-1}$ for GaAs/AlGaAs at 124\,K and 2.7\,mrad\,nm$^{-1}$ for Ta$_2$O$_5$/SiO$_2$. The slope is linear to within 1\% over $\pm2$\,nm. For the four-mirror ring (FSR 300\,MHz) this means
\begin{equation}
\frac{d\dnu}{d\lambda}=0.63\ {\rm MHz\,nm^{-1}}\ \ ({\rm AlGaAs}),\qquad0.52\ {\rm MHz\,nm^{-1}}\ \ ({\rm Ta_2O_5/SiO_2}).
\label{eq:disp}
\end{equation}
A uniform layer-thickness error $\epsilon$ moves $\lambda^\ast$ by $\epsilon\lambda^\ast$. An error of 0.1\% leaves a splitting of 1.0\,MHz (AlGaAs) or 0.8\,MHz (Ta$_2$O$_5$/SiO$_2$) at 1542\,nm, nulled by tuning 1.5\,nm. The 2.5\,MHz splitting of the Ta$_2$O$_5$/SiO$_2$ coatings of DANCE Act-1~\cite{Oshima2023} corresponds to $\epsilon\simeq0.31\%$ in this model, a plausible fabrication tolerance. We therefore specify a laser tuning range of $\pm5$\,nm, covering $\epsilon\le0.32\%$. Either a widely tunable seed phase-locked to the comb provides this, or a coating run is pre-selected to $\lambda^\ast=1542\pm0.5$\,nm, in which case the $\pm0.5$\,nm thermal tuning of a fiber laser suffices. The squeezer and the second-harmonic stage follow by temperature tuning of their phase matching.

The crystal-axis term of Eq.~(\ref{eq:dnuSi}) is 210\,kHz for parallel axes, 0.3\,nm of tuning, and about 10\,kHz after 2+2 crossing with 5\% mismatch. The other terms of the budget are small. The splitting depends on the laser frequency only through Eq.~(\ref{eq:disp}), i.e.\ with a coefficient of $0.63\,{\rm MHz\,nm^{-1}}/(126\,{\rm GHz\,nm^{-1}})=5\times10^{-6}$. The 95\,Hz tolerance of Stage~2 thus corresponds to 20\,MHz of laser frequency, trivially held by the comb. The thermo-optic shift of the coating, $d\lambda^\ast/dT\simeq0.05$\,nm\,K$^{-1}$ at 124\,K, gives $d\dnu/dT\simeq30$\,kHz\,K$^{-1}$. This makes the coating temperature the fine actuator of the Stage-3 loop (\textcolor{linkcol}{Sec.~III}), and a 100\,Hz tolerance requires it to be stable to 3\,mK. With the 0.1\,K static heating of \secref{sec:heat}, this corresponds to 3\% circulating-power stability within the servo bandwidth.

%=====================================================================
\section{Sideband bookkeeping for a bichromatic local oscillator}
\label{sec:E}
%=====================================================================
Let $\hat b(\Omega)$ annihilate a photon of the p-port field at $\omega_0+\Omega$. A local oscillator tone of amplitude $\alpha_L$ at $\omega_0+\Omega_L$ produces a balanced-homodyne photocurrent whose component at analysis frequency $f$ is
\begin{equation}
\hat\imath(f)\propto\alpha_L\bigl[\hat b(\Omega_L+f)+\hat b^\dagger(\Omega_L-f)\bigr].
\label{eq:hd}
\end{equation}
\emph{Carrier homodyne} ($\Omega_L=0$, $|\alpha_L|^2=P_{\rm LO}$) at $f=m_a$ measures the pair quadrature $\hat X_A=\hat b(m_a)+\hat b^\dagger(-m_a)$. Both signal sidebands enter coherently, with signal amplitude $2\sqrt{P_{\rm LO}}\,s$, and the noise variance is $P_{\rm LO}N_A$ (with $N_A=1$ for vacuum).

\emph{Bichromatic LO}: two tones at $\pm\Omega_0$, each of power $P_{\rm LO}/2$. Summing Eq.~(\ref{eq:hd}) over both tones at $f=\delta$ with $\Omega_0=m_a+\delta$ gives
\begin{equation}
\hat\imath(\delta)\propto\sqrt{\tfrac{P_{\rm LO}}{2}}\Bigl\{\underbrace{\bigl[\hat b(-m_a)+\hat b^\dagger(m_a)\bigr]}_{\text{signal pair }A}+\underbrace{\bigl[\hat b(m_a+2\delta)+\hat b^\dagger(-m_a-2\delta)\bigr]}_{\text{image pair }B}\Bigr\}.
\label{eq:blocurrent}
\end{equation}
The squeezed vacuum of a degenerate OPO correlates $\omega_0+x$ with $\omega_0-x$, so pairs $A$ and $B$ are each in a squeezed state, with noise $N_A$ and $N_B$ given by Eqs.~(\ref{eq:NT}) or (\ref{eq:NR}) at $m_a$ and $m_a+2\delta$. They are independent of each other. The signal amplitude is $\sqrt{P_{\rm LO}/2}\cdot2s$ and the noise variance $(P_{\rm LO}/2)(N_A+N_B)$, so that
\begin{equation}
\frac{\rm SNR_{BLO}}{\rm SNR_{hom}}=\frac{N_A}{N_A+N_B}.
\label{eq:bloratio}
\end{equation}
For $N_A=N_B$ this is the 3\,dB penalty. For configuration (R) at critical coupling with $m_a\ll\kappa_p\ll\delta$, $|r(m_a)|\to0$ and $|r(m_a+2\delta)|\to1$, so $N_A\to1$ and $N_B\to V_0$. The ratio is then $1/(1+V_0)$, a penalty of 0.4\,dB for $V_0=0.1$. For configuration (T), $|t(m_a+2\delta)|\to0$ gives $N_B\to1$. With $N_A=0.25$ (6\,dB detected) the ratio is $0.2$, a penalty of 7\,dB.

For $\delta=0$ the two pairs coincide. Equation~(\ref{eq:blocurrent}) becomes $\sqrt{P_{\rm LO}/2}\,(\hat X_A+\hat X_A^\dagger)$, a single quadrature of the demodulated signal at DC. A pair of BLO measurements in quadrature is then equivalent to carrier homodyne followed by I/Q demodulation at $m_a$.

\bibliography{axion}